\documentclass[aps,prapplied,reprint,superscriptaddress,longbibliography]{revtex4-2}

\usepackage{mathrsfs}
\usepackage{amsmath}
\usepackage{graphicx}
\usepackage{multirow}
\usepackage{bm}
\usepackage{color}
\usepackage{multirow}
\usepackage[table,xcdraw]{xcolor}
\usepackage{lineno}
\usepackage{ulem}

\begin{document}

\title{Dynamically encircling a singularity nexus for chiral state transfer}

\author{Xiaohan Wang}
\thanks{These authors contributed equally to this work}
\affiliation{National Laboratory of Solid State Microstructures, Nanjing University, Nanjing 210093, China}
\affiliation{Shishan Laboratory, Nanjing University, Suzhou 215163, China}
\affiliation{Jiangsu Key Laboratory of Quantum Information Science and Technology, Nanjing University, Suzhou 215163, China}

\author{Jie Zhao}
\email[]{jiezhao@nju.edu.cn}
\thanks{These authors contributed equally to this work}
\affiliation{National Laboratory of Solid State Microstructures, Nanjing University, Nanjing 210093, China}
\affiliation{Shishan Laboratory, Nanjing University, Suzhou 215163, China}
\affiliation{Jiangsu Key Laboratory of Quantum Information Science and Technology, Nanjing University, Suzhou 215163, China}

\author{Jing-Xin Liu}
\thanks{These authors contributed equally to this work}
\affiliation{National Laboratory of Solid State Microstructures, Nanjing University, Nanjing 210093, China}
\affiliation{Collaborative Innovation Center of Advanced Microstructures, Nanjing 210093, China}

\author{Jian-Qi Zhang}
\email{changjianqi@gmail.com}
\affiliation{State Key Laboratory of Magnetic Resonance and Atomic and Molecular Physics, Wuhan Institute of Physics and Mathematics, Innovation Academy of Precision Measurement Science and Technology, Chinese Academy of Scie nces, Wuhan 430071, China}

\author{Keyu Xia}
\affiliation{Shishan Laboratory, Nanjing University, Suzhou 215163, China}
\affiliation{College of Engineering and Applied Sciences, National Laboratory of Solid State Microstructures, Nanjing University, Nanjing 210023, China}
\affiliation{Hefei National Laboratory, Hefei 230088, China}

\author{Yang Yu}
\email{yuyang@nju.edu.cn}
\affiliation{National Laboratory of Solid State Microstructures, Nanjing University, Nanjing 210093, China}
\affiliation{Shishan Laboratory, Nanjing University, Suzhou 215163, China}
\affiliation{Jiangsu Key Laboratory of Quantum Information Science and Technology, Nanjing University, Suzhou 215163, China}
\affiliation{Synergetic Innovation Center of Quantum Information and Quantum Physics, University of Science and Technology of China, Hefei, Anhui 230026, China}
\affiliation{Hefei National Laboratory, Hefei 230088, China}

\date{\today}

\begin{abstract}
Singularities, ubiquitous across diverse branches of physics, give rise to extraordinary physical phenomena and technological applications. A prominent example is the exceptional point, where the coalescence of eigenstates in the parameter space shapes a unique landscape that enables the control of chiral behaviors. However, in certain non-Hermitian systems and under specific exceptional-point-encircling protocols, the resulting chiral response can be sensitive to accumulated dissipation during the evolution, so persistent steady-state chirality is not universally guaranteed. Here, we experimentally investigate steady-state chirality in a fully controllable nonlinear cavity magnonics system, where the coalescence of the stable-state surfaces forms a singularity nexus. By dynamically encircling the singularity nexus, which serves as the geometric organizing center of the steady-state bifurcation landscape and thereby enforces a deterministic state-switching sequence around it, we demonstrate deterministic chiral state transfer. We show that the deterministic chiral state transfer arises from the steady-state evolution of the system, and is inherently rooted in the global geometric connectivity of the surrounding manifold. Our method provides a general framework applicable to a wide range of nonlinear systems, opening up a promising avenue for designing chiral microwave and optical devices by exploiting the singularity nexus.
\end{abstract}

\pacs{xxxxxx}

\maketitle
\section{Introduction}
Critical coalescences in parameter space manifest as a distinct class of singularities that are ubiquitous across diverse physical systems, fundamentally underpinning an array of exotic phenomena and technological applications~\cite{Tang2020S,Zhou2023NC}.
Owing to their unusual physical characteristics and distinct geometric landscapes, singularities have been exploited to suppress environmental noise and quantum fluctuations~\cite{Greywall1994PRL,Yurke1995PRA,Kenig2012PRE,bu2023enhancement}, enhance the performance of high-precision metrology~\cite{Liu2016PRL,Chen2017N,Lai2019N,Hokmabadi2019N,Kononchuk2022N,Hodaei2017N,Bai2022NSR,Aldridge2005PRL,Ruan2024NP,Xu2024NN,Mi2026PRL}, and enable the development of nonreciprocal and chiral photonic or phononic devices~\cite{Miri2019S,Fleury2014S,Peng2014NP,Maayani2018N,Xia2018PRL,Huang2018PRL,Gao2015N,Doppler2016N,Xu2016N,Yoon2018N,Zhang2018PRX,Liu2021PRL,Nasari2022N,Hassan2017PRL}.
A particularly intriguing manifestation of such nonreciprocal and chiral behaviors occurs when singularities, especially exceptional points, are dynamically encircled~\cite{Miri2019S,ozdemir2019parity,li2023exceptional,lu2025quantum,Wang2019OL,Zhang2019CP,Ho2024,Zhang2025OL,He2025PRL}. These chiral behaviors play a pivotal role in quantum information processing and chiral quantum optics~\cite{lodahl2017chiral,Li2021OE}. However, under specific dynamical protocols, accumulated dissipation may suppress or even extinguish chiral behavior over sufficiently long evolution times~\cite{Hassan2017PRL,gao2025photonic}, raising the question of whether singularities can enable steady-state chirality.

Recent interest in singularities has increasingly focused on exploring higher-order singularities, which promise enhanced performance but typically require precise control of multiple degrees of freedom or strong nonlinear interactions~\cite{Hodaei2017N,wang2023experimental,Zhou2023NC}.
Among these higher-order singularities, the singularity nexus is a pitchfork-type bifurcation point that occurs in nonlinear multistable systems when multiple folds ($\geq 2$) merge tangentially, representing a new class of nonlinear singularities~\cite{Zhou2023NC}. While singularity nexuses have been suggested as a promising avenue for enhancing sensitivity in precision sensing~\cite{Zhou2023NC,Mi2026PRL}, their underlying physical properties remain largely unexplored.
This naturally raises the question of whether such nonlinear singularities can induce chiral behavior, analogous to that associated with exceptional points~\cite{Doppler2016N,Hassan2017PRL,Zhang2018PRX,Liu2021PRL,Nasari2022N}.

\begin{figure*}[hptb]
\includegraphics[width=16cm]{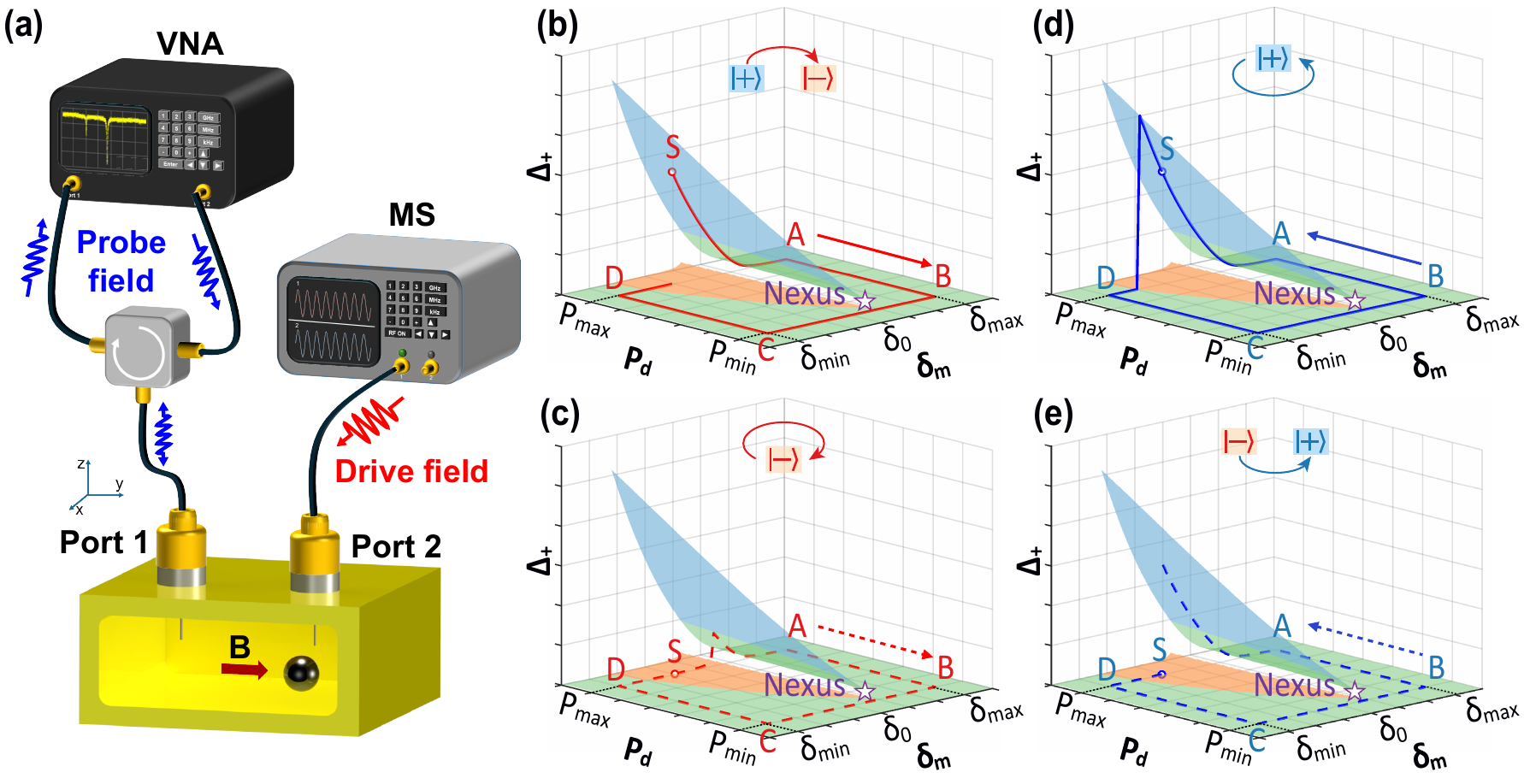}
\caption{\label{fig1} Realization of dynamically encircling the singularity nexus ($\delta_n$, $P_{n}$) in the parameter space of a cavity-magnon polariton system.
(a) Schematic of the experimental setup. A small yttrium iron garnet (YIG) sphere is placed in a 3D microwave cavity, enabling strong coupling to the $\rm TE_{101}$ mode. The static magnetic bias field is parallel to the [100] crystallographic axis of the YIG sphere. A vector network analyzer (VNA), connecting to Port 1 of the cavity through a circulator, is used for probe signal injections and detections. The microwave drive ejected from a microwave source (MS) is input at Port 2 to drive the cavity mode.
(b)-(e) Closed rectangular loops in the parameter space and the corresponding cavity-magnon polariton frequency shifts $\Delta_{+}$ on the stable-state surfaces around the singularity nexus, starting from the initial states in the bistable regime. Red arrows indicate dynamically encircling the singularity nexus in the clockwise direction, while the blue arrows denote the encircling in the counterclockwise direction. In the bistable regime, the blue surface, representing the stable CMP states with a larger frequency shift, is designated as the higher-frequency surface, while the orange surface, corresponding to a smaller frequency shift, is designated as the lower-frequency surface. The parameter region where both these surfaces coexist is the bistable region, and the point where the two surfaces intersect is the singularity nexus, denoted by a purple pentagram. The monostable regime is marked by the green region.}
\end{figure*}

The hybrid cavity magnonics system provides an ideal platform for exploring these nonlinear singularities due to its high controllability and inherent nonlinearity~\cite{Wang2018PRL, Shen2022PRL, Shen2021PRL}. In such systems, the coupling of magnons with optical photons~\cite{Zhang2016PRL,Osada2016PRL}, microwave photons~\cite{Tabuchi2014PRL,Zhang2014PRL,Zhang2015nQI,Qian2024PRL}, phonons~\cite{Zhang2016SA,Potts2021PRX,Xu2023PRLa,Xiong2023FR,Xiong2024APL}, and superconducting qubits~\cite{Tabuchi2015S,LachanceQuirion2020S,Xu2023PRL} has enabled diverse quantum functionalities. Particularly, the magnetocrystalline anisotropy in yttrium iron garnet (YIG) spheres gives rise to a significant Kerr effect~\cite{Wang2016PRB}, which allows for the precise engineering of multistable landscapes and their associated bifurcation points~\cite{Wang2018PRL,Shen2022PRL,Shen2021PRL}. The ability to dynamically tune these nonlinear interactions makes cavity magnonics uniquely suited for probing the complex steady-state manifolds of the singularity nexus. Investigating the chiral dynamics of cavity-magnon polaritons (CMPs) in this context not only addresses the stability of nonlinear singularities but also opens a new regime for robust information processing in hybrid systems.

Here, we report the first experimental observation of chiral state transfers in CMPs by dynamically encircling a singularity nexus at the starting point of CMP bistability. By designing closed rectangular loops that enclose the singularity nexus and setting starting points of the steady-state evolutions within the bistable regime, we observe chiral state transfer along the encircling loops. During the evolutions, the transitions from the bistable to monostable regimes ensure the chiral nature of the state transfer. Hence, these chiral behaviors correspond to steady chiral results, which are fundamentally different from those observed at exceptional points~\cite{Miri2019S,ozdemir2019parity,li2023exceptional,lu2025quantum}, where dissipation tends to destroy the chiral response over time~\cite{Hassan2017PRL,gao2025photonic}. Our scheme is grounded in nonlinear bistability, the existence of stable steady-state branches ensures the stability of the chiral behavior. The singularity nexus, in turn, serves as the central geometric organizer of the steady-state bifurcation landscape and, along appropriately chosen trajectories that encircle it, constrains the state-switching sequence, thereby enabling deterministic chiral state transfer. Together, these features establish a promising nonlinear route toward chiral and nonreciprocal functionalities. Our study demonstrates that cavity magnonics not only serves as a versatile platform for exploring these unique singularities but also provides a powerful avenue for exploring their physical mechanisms.

\section{Experimental setup}
As depicted in Fig.~\ref{fig1}(a), we position a YIG sphere with a diameter of $0.75$ mm in a three-dimensional (3D) rectangular oxygen-free-copper cavity with inner dimensions of 40 $\times $ 20 $\times $ 8 mm$^{3}$. The cavity has one input-output port (Port 1) for measuring the reflection spectrum of the probe field and one input port (Port 2) for injecting the microwave field. The cavity mode TE$_{101}$ at frequency $\omega _{a}/2\pi =8.246\text{ GHz}$ takes decay rates $\kappa _{1}/2\pi =1.09\text{ MHz}$ and $\kappa _{2}/2\pi =2.97\text{ MHz}$ at Port 1 and Port 2, respectively. Considering an intrinsic loss for the cavity mode $\kappa _{int}$ , we can get the total decay rate of the TE$_{101}$ mode as $\kappa _{a}/2\pi =(\kappa _{1}+\kappa _{2}+\kappa _{int})/2\pi =6.36\text{ MHz}$.

In the YIG sphere, the collective spin excitation of the Kittel mode gives rise to a magnon mode $\hat{m}$~\cite{Kittel1948PR}. The frequency of the magnon mode, $\omega _{m}=\gamma |\vec{B}|$, can be controlled by the external magnetic bias field $\vec{B}$, where $\gamma =28.0\text{ GHz/T}$ is the gyromagnetic ratio. The Kittel mode is the uniform ferromagnetic mode of the YIG sphere, with a decay rate $\kappa_m/2\pi=1.01\text{ MHz}$. In the experiment, we set the Kittel-mode magnons in resonance with the cavity TE$_{101}$ mode via magnetic dipole interaction, achieving a magnon-photon coupling strength of $g_{ma}/2\pi=32.65\text{ MHz}$. This coupling results in an anticrossing of energy levels, leading to two branches of  CMPs at frequency $\omega_{\pm}$:

\begin{equation}
\omega _{\pm }(\omega)=(\omega _{a}+\omega)/2\pm \sqrt{(\omega _{a}-\omega)^{2}/4+g_{ma}^{2}}.\label{eqzero}
\end{equation}

\noindent Besides, the anticrossing of energy levels also implies that our system works in a strong coupling regime ($g_{ma}>\kappa_{a},\kappa _{m}$).

By applying a strong drive field on the cavity mode $\hat{a}$, we can significantly excite the magnon mode $\hat{m}$ and stimulate its self-Kerr nonlinear effect, characterized by the coefficient $K$, via the cavity-magnon coupling. This self-Kerr effect arises from the magnetocrystalline anisotropy of the YIG~\cite{Wang2018PRL}. To ensure a positive Kerr coefficient ($K>0$), we set the magnetic bias field parallel to the $[100]$ crystallographic axis of the YIG sphere. 

Under these conditions, we obtain the steady-state equation for the magnon frequency shift $\Delta _{m}$~\cite{Wang2018PRL}:

\begin{equation}
		[(\Omega +\Delta _{m})^{2}+\Gamma ^{2}]\Delta _{m}-cP_{d}=0.\label{2}
\end{equation}

\noindent Here, $P_{d}$ and $\omega _{d}$ are the power and frequency of the drive field, respectively.
$\delta_a = \omega_a - \omega_d$ ($\delta_{m}=\omega _{m}-\omega _{d}$) is the detuning between the cavity (magnon) mode frequency and drive frequency. $\Delta _{m}=2K|m_s|^2$ characterizes the nonlinear frequency shift of the magnon mode, with $|m_s|^2$ being the magnon population. $\Omega =\delta_m-g_{ma}^{2}\delta _{a}/\lambda $, $\Gamma =\kappa_{m}/2+g_{ma}^{2}\kappa _{a}/2\lambda $, $\lambda =\delta_{a}^{2}+\kappa_{a}^{2}/4$, and $c=2\kappa _{2}Kg_{ma}^{2}/\hbar \lambda \omega _{d}$.
The above cubic equation (\ref{2}) for the magnon frequency shift $\Delta_m$ enables the realization of the bistability of $\Delta_m$. Then, we define the CMP frequency shift $\Delta_{+}$ of the upper branch via Eq.~(\ref{eqzero}) as $\Delta_+=\omega_+(\omega_m+\Delta_m)-\omega_+(\omega_m)$. 

\section{Physical Mechanism}
In parameter space $\delta_m - P_d$ , the steady state solutions of Eq.~\eqref{2} exhibit a bistable regime bounded by two fold (double-root) branches associated with the higher- and the lower-frequency stable states.
From the perspective of catastrophe theory, these branches terminate at a triple-root singularity that marks the onset of bistability. 
Geometrically, this singularity acts as a third-order nexus, serving as an organizing center of the surrounding landscape.
To characterize this organizing singularity, we employ the Sylvester determinant to construct a complex number parameterized by the coefficients of  the steady-state polynomial in Eq.~\eqref{2}. The zeros of this number identifies the root degeneracies, while its phase winding defines a non-trivial nexus winding number $n_{\mathrm{nexus}}$ to characterize the encirclement of the singularity nexus in parameter space~\cite{SM}\nocite{Arnold1985,Gelfand1994}. Since the nexus is formed by the intersection of two fold branches, parametric loops enclosing it ($n_{\mathrm{nexus}} = 1$) and those bypassing it ($n_{\mathrm{nexus}} = 0$) correspond to two different classes of chiral state transfer processes.

For loops that encircle the singularity nexus ($n_{\mathrm{nexus}} = 1$), the singularity nexus acts as a geometric organizing center of the bistable steady-state bifurcation landscape, strictly dictating the state-switching sequence. This characteristic ensures the chirality induced by encircling the singularity nexus is highly insensitive to the substantial loop deformations. By contrast, non-encircling loops ($n_{\mathrm{nexus}} = 0$) can also yield chiral state transfer, as illustrated by loop $\rm L_5$ in the Supplementary Material, but their outcomes depend more directly on local and path-dependent bistability-boundary crossings. Such protocols are therefore more susceptible to loop deformations, such as shrinking, shifting, or reshaping, and may lose their chiral response as a result \cite{SM}. The winding number $n_{\mathrm{nexus}}$ thus characterizes the encirclement of the singularity nexus, rather than acting as a universal criterion for chiral state transfer. To systematically study these geometric properties, we thus focus on loops with $n_{\mathrm{nexus}} = 1$ in the subsequent experiments.

We can experimentally access the singularity nexus within the $\delta_{\mathrm{m}}-P_{\mathrm{d}}$ plane by measuring the CMP frequency shift $\Delta_{+}$ as a function of the drive power $P_{\mathrm{d}}$ and detuning $\delta_{\mathrm{m}}$. By fitting the variations of $\Delta_{+}$ versus $P_{\mathrm{d}}$ with different detuning $\delta_{\mathrm{m}}$, we identify the singularity nexus at the point ($\delta_{\mathrm{n}}$,$P_{\mathrm{n}}$)  with $\delta_{\mathrm{n}}/2\pi \approx 12.0~\mathrm{MHz}$ and $ P_{\mathrm{n}}\approx 4.0~\text{mW}$ \cite{SM}. Therefore, when $P_{\mathrm{d}}<P_{\mathrm{n}}$, each detuning $\delta_{\mathrm{m}}$ corresponds to a unique CMP frequency shift $\Delta_{+}$. In contrast, for $P_{\mathrm{d}}>P_{\mathrm{n}}$, a single detuning $\delta_{\mathrm{m}}$ could yield two different CMP frequency shifts $\Delta_{+}$ in the bistable regime. The emergence of bistability in $\Delta_{+}$, transitioning from a monostable to a bistable regime, marks the presence of the singularity nexus at $P_{\mathrm{d}} = P_{\mathrm{n}}$.

As illustrated in Figures \ref{fig1}(b)-\ref{fig1}(e), the landscape around the singularity nexus is comprised of accessible CMP statble surfaces $\Delta_+$ arising from the nonlinear Kerr effect. The blue surface, characterized by  a larger frequency shift, corresponds to the higher-frequency CMP surface (denoted as the state $\left\vert + \right\rangle$), while the orange surface with a smaller frequency shift represents the lower-frequency surface (denoted as the state $\left\vert - \right\rangle$). Due to the strong Kerr nonlinearity, the symbols $\left\vert \pm \right\rangle$ do not denote traditional linear orthogonal eigenstates, but rather represent the steady-state CMP modes characterized by distinct, macroscopically large CMP occupation numbers in the bistable regime. Owing to the intrinsic stability of the steady-state surfaces around the singularity nexus, the CMP frequency shift $\Delta_{+}$ follows dynamically stable trajectories, with transitions between the two stable surfaces occurring exclusively at the bistability boundaries. This stability profile contrasts sharply with the landscape around an exceptional point~\cite{Miri2019S,ozdemir2019parity,li2023exceptional,lu2025quantum}, which incorporates both stable and unstable surfaces, often leading to spontaneous nonadiabatic transitions from unstable to stable states. 

The landspace around the singularity nexus ensures the asymmetric connections between the bistable surfaces and its outside monostable surfaces, which lead to the transitions occuring at the bistability boundaries are asymmetric, as shown in Figures \ref{fig1}(b)-\ref{fig1}(e). During an increasing sweep of $\delta_m$, a system initialized on the lower-frequency surface is driven to the higher-frequency surface upon reaching the bistability boundary. Conversely, if starting on the higher-frequency surface, the system remains on that surface throughout the evolution. In contrast, during a decreasing sweep of $\delta_m$, the system transitions from the higher-frequency surface to the lower one if it originates from the higher surface, but stays sequestered on the lower branch if initialized there. Therefore, the global landscape around the singularity nexus enforces the loop trajectories crossing the bistability boundaries in a fixed sequence, leading to the deterministic chiral state transfer. In this process, the singularity acts as an organizer of the nonlinear parameter space and bistable switching landscape, analogous to the role of encirling an exceptional point in non-Hermitian systems.

\begin{figure}[t]
	\includegraphics[width=8cm]{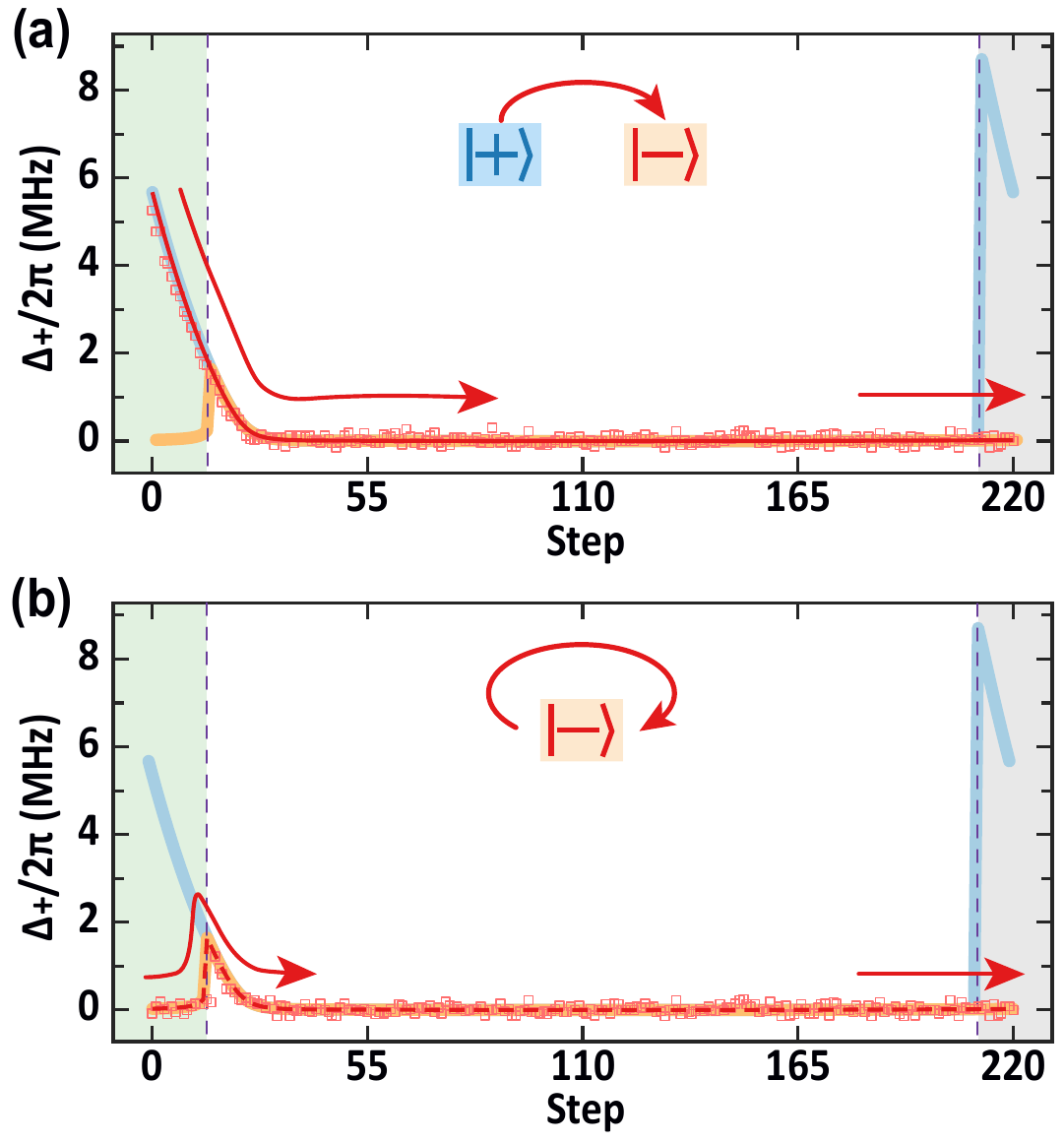}
	\caption{\label{fig2} Chiral state transfer in the clockwise direction. (a) Dynamically encircling the singularity nexus starting from the state $\left\vert+\right\rangle$ on the higher-frequency surface . (b) Dynamically encircling the singularity nexus starting from the state $\left\vert-\right\rangle$ on the lower-frequency surface. The evolution of the frequency shift $\Delta_+$ is detected from output spectra. The green shadowed and gray shadowed area  denote the bistable regime. Dynamically encircling the singularity nexus results in the final state $\left\vert-\right\rangle$ on the lower-frequency surface.}
\end{figure}

\begin{figure}[t]
	\includegraphics[width=8cm]{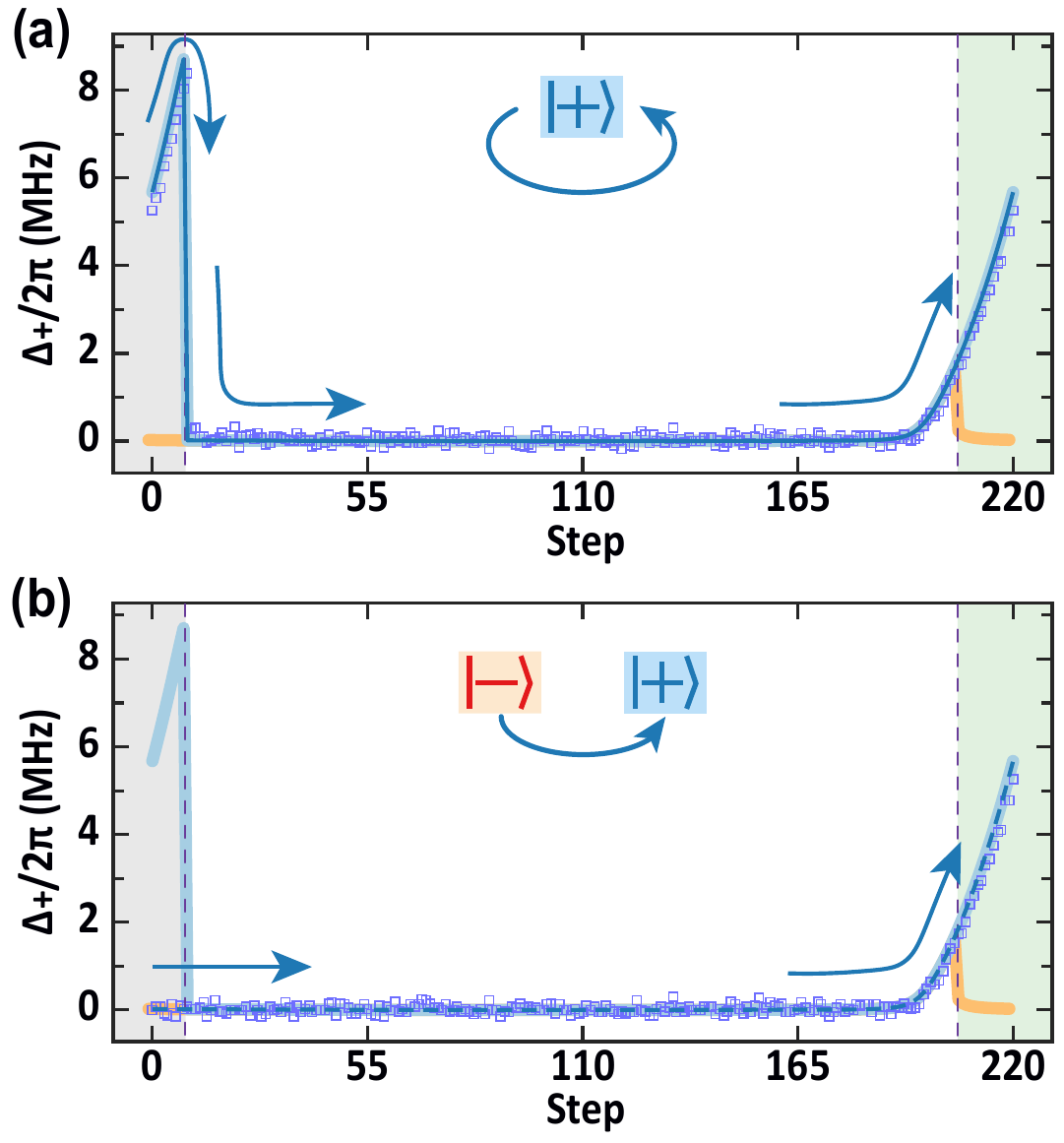}
	\caption{\label{fig3} Chiral state transfer in the counterclockwise direction. (a) Dynamically encircling the singularity nexus starting from the state $\left\vert+\right\rangle$ on the higher-frequency surface. (b) Dynamically encircling the singularity nexus starting from the state $\left\vert-\right\rangle$ on the lower-frequency surface. The evolution of the frequency shift $\Delta_+$ is detected from output spectra. The green shadowed and gray shadowed area represent the bistable regime. Dynamically encircling the singularity nexus results in the final state  $\left\vert+\right\rangle$ on the higher-frequency surface.}
\end{figure}

\section{Experimental Results}
To experimentally investigate the chiral state transfer generated by dynamically encircling the singularity nexus, we systematically measure the steady-state CMP frequency shift, $\Delta_{+}$, at room temperature. The CMP frequency shift $\Delta_{+}$ is first initialized at the starting point S($\delta _{0}, P_{\max }$) within bistable regime. At this point, the system can be initialized into one of two distinct steady states, denoted as $|+\rangle$ and $|-\rangle$, depending on the preparation protocol. The initial state $\left\vert+\right\rangle$ on the higher-frequency surface is prepared by fixing the power at $P_{\max}$ and decreasing the detuning from $\delta_{\max}$ to $\delta_0$, while the initial state $\left\vert-\right\rangle$ on the lower-frequency surface can be achieved by fixing the detuning at $\delta_0$ and increasing the power from $P_{\min}$ to $P_{\max}$. Subsequently, we modulate both $\delta_m$ and $P_{d}$ to trace a closed rectangular loop in either clockwise (CW) or counterclockwise (CCW) directions, as shown in Figures \ref{fig1}(b)-\ref{fig1}(e). We then record the dynamical evolutions of the CMP frequency shift $\Delta_{+}$ along these trajectories for two different initial states $\left\vert+\right\rangle $ and $\left\vert -\right\rangle $, respectively. In experiments, we set the power as $P_{\min }\simeq 0.0~\text{mW}$ and $P_{\max }=50.0~\text{mW}$, and the detuning as $\delta_0/2\pi=-7.0~\text{MHz}$, $\delta_{\min}/2\pi =-26.0~\text{MHz}$  and $\delta _{\max }/2\pi =34.0~\text{MHz}$. The corresponding closed rectangular loop in parameter space is thus defined by the extrema $(P_{\max}, P_{\min}, \delta_{\max}, \delta_{\min})$.

Fig.~\ref{fig2} illustrates the experimental results of the dynamic CW encirclement of the singularity nexus. In Fig.~\ref{fig2}(a), we initialize the CMP frequency shift $\Delta_{+}$ in state $\left\vert +\right\rangle$, corresponding to the higher-frequency surface within the bistable regime. As the system dynamically encircles the singularity nexus, $\Delta_{+}$ evolves along the stable-frequency surfaces. Upon completion of the closed rectangular loop in the CW direction, the CMP frequency shift $\Delta_{+}$ evolves into the final state $\left\vert -\right\rangle$ on the lower-frequency surface. This process demonstrates that the system is transferred from the initial state $\left\vert +\right\rangle$ to the final state $\left\vert -\right\rangle $ by dynamically encircling the singularity nexus in the CW direction, as illustrated in Fig.~\ref{fig1}(b). In Fig.~\ref{fig2}(b), we initialize the CMP frequency shift $\Delta_{+}$ in state $\left\vert-\right\rangle$. Upon traversing the same rectangular loop in the CW direction, the final state remains $\left\vert -\right\rangle$, as illustrated by the corresponding trajectory in Fig.~\ref{fig1}(c). A comparison of Fig.~\ref{fig2}(a) and Fig.~\ref{fig2}(b) reveals that for a CW encirclement, the system deterministically converges to state $\left\vert-\right\rangle$ on the lower-frequency surface, regardless of whether it starts in state $\left\vert+\right\rangle$ or $\left\vert-\right\rangle$.

The experimental results for dynamic encirclement of the singularity nexus in the CCW direction is illustrated in Fig.~\ref{fig3}. In Fig.~\ref{fig3}(a) and Fig.~\ref{fig3}(b), we initialize the CMP frequency shift $\Delta_{+}$ in states $\left\vert+\right\rangle $ and $\left\vert -\right\rangle $, respectively. After dynamically encircling the singularity nexus in the CCW direction, both initial states converge to the state $\left\vert+\right\rangle $ on the higher-frequency surface, as illustrated in Figs.~\ref{fig1}(d) and \ref{fig1}(e).

These experimental findings demonstrate that the final states of our system is governed solely by the encirclement direction rather than the initial state, providing a clear signature of chiral behavior. Remarkably, all measured trajectories of the CMP frequency shift $\Delta_{+}$ are in excellent agreement with the corresponding theoretical predictions. To elucidate the underlying chiral mechanism, we perform numerical simulations of the quasi-steady evolution along the closed rectangular loops. These numerical results faithfully reproduce the observed chiral behavior, demonstrating that chirality stems from the landscape around the singularity nexus \cite{SM}.

On the other hand, parametric loops bypassing the singularity nexus may still yield chiral state transfer. However, the outcome depends heavily on local bistable transitions as the trajectory traverses bistability boundaries, rather than being determined by the global geometric landscape \cite{SM}. These findings establish the singularity nexus as the pivotal organizing center that shapes the nonlinear parameter space and determines the sequence of bistable transitions. Consequently, the chiral behaviors associated with encircling versus bypassing the nexus are rooted in two fundamentally distinct mechanisms: one rigorously dictated by the global geometric landscape, and the other highly sensitive to localized trajectory crossings.

Our chiral mechanism fundamentally differs from those mediated by conventional exceptional points~\cite{Xu2016N,Doppler2016N,Hassan2017PRL,Zhang2018PRX,Liu2021PRL,Nasari2022N}, where chiral behavior may depend on the specific dynamical protocol and  susceptible to accumulated dissipation over long evolution times~\cite{Hassan2017PRL,gao2025photonic}. In contrast, the singularity nexus organizes the steady-state manifold into a cohesive global geometry, enabling deterministic chiral state transfer via its dynamical encirclement. This behavior reflects the global geometric connectivity of the underlying steady-state landscape. Moreover, compared with recent work in a nonlinear NV-van der Pol system~\cite{Wang2026NP}, our experiment demonstrates that the nexus-induced chirality is inherently deterministic and geometric. Finally, our biparametric control scheme unlocks a degree of freedom absent in previous single-parameter electromechanical frameworks~\cite{Zhou2023NC}, offering a versatile paradigm for exploring chiral behavior.

\section{Conclusion}
We experimentally demonstrate chiral state transfer by encircling a singularity nexus. Such chiral behavior arises from the unique physical properties and special landscape around the singularity nexus. Furthermore, the singularity nexus acts as the organizing center of the steady-state bifurcation landscape and thereby enforces a deterministic state-switching sequence around it, imparting determinism to the chiral state transfer and insensitivity to parameter loop deformations. Our finding underscore the transformative potential of the nonlinear phenomena for engineering chirality in diverse physical systems~\cite{strogatz2001nonlinear,boyd2008nonlinear,shukla2010nonlinear}, including optomechanics~\cite{aspelmeyer2014cavity}, cavity magnonics~\cite{rameshti2022cavity}, atoms~\cite{budker2002resonant,gross2010nonlinear,liu2022nonlinear}, nonlinear optics~\cite{dudley2009ten,chang2014quantum}, nonlinear mechanical resonators~\cite{lifshitz2008nonlinear,hajjaj2020linear}, and nonlinear acoustics~\cite{nassar2020nonreciprocity}. Beyond fundamental insights, our findings open practical avenues for functional technologies. Specifically, the deterministic and deformation-insensitive chiral state transfer realized by encircling the singularity nexus provides a viable route toward reconfigurable nonreciprocal devices~\cite{Arkhipov2023NC} and memory cells~\cite{Shen2021PRL}, while also offering prospects for engineering chiral quantum entanglement~\cite{Huang2026OE}.

\begin{acknowledgments}
This work was partly supported by the Innovation Program for Quantum Science and Technology (Grant No. 2021ZD0301702), the National Natural Science Foundation of China (NSFC) (Grant Nos. 12205147, 11890704, 92476115 and U21A20436), the Natural Science Foundation of Jiangsu Province, China (Grant Nos. BE2021015-1 and BK20232002), the Natural Science Foundation of Shan-dong Province (Grant No. ZR2023LZH002).
\end{acknowledgments}

\normalem
\bibliography{reference}
\end{document}


\title{Supplementary Materials for Dynamically encircling a singularity nexus for chiral state transfer}

\author{Xiaohan Wang}
\thanks{These authors contributed equally to this work}
\affiliation{National Laboratory of Solid State Microstructures, Nanjing University, Nanjing 210093, China}
\affiliation{Shishan Laboratory, Nanjing University, Suzhou 215163, China}
\affiliation{Jiangsu Key Laboratory of Quantum Information Science and Technology, Nanjing University, Suzhou 215163, China}

\author{Jie Zhao}
\email[]{jiezhao@nju.edu.cn}
\thanks{These authors contributed equally to this work}
\affiliation{National Laboratory of Solid State Microstructures, Nanjing University, Nanjing 210093, China}
\affiliation{Shishan Laboratory, Nanjing University, Suzhou 215163, China}
\affiliation{Jiangsu Key Laboratory of Quantum Information Science and Technology, Nanjing University, Suzhou 215163, China}

\author{Jing-Xin Liu}
\thanks{These authors contributed equally to this work}
\affiliation{National Laboratory of Solid State Microstructures, Nanjing University, Nanjing 210093, China}
\affiliation{Collaborative Innovation Center of Advanced Microstructures, Nanjing 210093, China}

\author{Jian-Qi Zhang}
\email{changjianqi@gmail.com}
\affiliation{State Key Laboratory of Magnetic Resonance and Atomic and Molecular Physics, Wuhan Institute of Physics and Mathematics, Innovation Academy of Precision Measurement Science and Technology, Chinese Academy of Sciences, Wuhan 430071, China}

\author{Keyu Xia}
\affiliation{Shishan Laboratory, Nanjing University, Suzhou 215163, China}
\affiliation{College of Engineering and Applied Sciences, National Laboratory of Solid State Microstructures, Nanjing University, Nanjing 210023, China}
\affiliation{Hefei National Laboratory, Hefei 230088, China}

\author{Yang Yu}
\email{yuyang@nju.edu.cn}
\affiliation{National Laboratory of Solid State Microstructures, Nanjing University, Nanjing 210093, China}
\affiliation{Shishan Laboratory, Nanjing University, Suzhou 215163, China}
\affiliation{Jiangsu Key Laboratory of Quantum Information Science and Technology, Nanjing University, Suzhou 215163, China}
\affiliation{Hefei National Laboratory, Hefei 230088, China}
\affiliation{Synergetic Innovation Center of Quantum Information and Quantum Physics, University of Science and Technology of China, Hefei, Anhui 230026, China}

\maketitle
\setcounter{secnumdepth}{3}   
\setcounter{tocdepth}{3}      
\tableofcontents

\section{The Kerr nonlinear cavity magnonics system and singularity nexus}

\subsection{Steady states of the Kerr nonlinear cavity magnonics system}\label{S3}

The Kerr nonlinear cavity magnonics system with a drive field can be described by the Hamiltonian

\begin{equation}
		\begin{aligned}
			\hat{H}&=\hat{H}_0+\hat{H}_K+\hat{H}_d,\\
			\hat{H}_0&=\omega_a\hat{a}^\dagger\hat{a}+\omega_m\hat{m}^\dagger\hat{m}+g_{ma}(\hat{a}^\dagger\hat{m}+\hat{a}\hat{m}^\dagger),\\
			\hat{H}_K&=K(\hat{m}^\dagger\hat{m})^2,\\
			\hat{H}_d&=+i\sqrt{\kappa_{2}}\epsilon_d(\hat{a}^\dagger e^{-i\omega_dt} - \mathrm{H.c.} ),
		\end{aligned}\label{E3}
\end{equation}

\noindent where $\hat{a}(\hat{a}^\dagger)$ and $\hat{m}(\hat{m}^\dagger)$ are the annihilation (creation) operator of the cavity mode and the magnon mode with resonant frequency $\omega_a$ and $\omega_m$, respectively. 
$g_{ma}$ is the coupling strength between the cavity mode and the magnon mode. 
$K$ is the Kerr coefficient. 
$\epsilon_d=\sqrt{P_d/\omega_d}$ is the amplitude of the drive field, and $P_d$ is the power of the drive field. Under the mean-field approximation, the Kerr-induced frequency contribution is given by $2K\langle\hat{m}^\dagger\hat{m}\rangle\hat{m}^\dagger\hat{m}$\cite{Wang2018PRL}. 
Accordingly, the nonlinear Hamiltonian can be linearized as

\begin{equation}
	\begin{aligned}
		\hat{H} &=\delta_a\hat{a}^\dagger\hat{a}+\delta_m\hat{m}^\dagger\hat{m}+2K\langle\hat{m}^\dagger\hat{m}\rangle\hat{m}^\dagger\hat{m}+g_{ma}(\hat{a}^\dagger\hat{m}+\hat{a}\hat{m}^\dagger)\\
		&+i\sqrt{\kappa_{2}}\epsilon_d(\hat{a}^\dagger -\mathrm{H.c.}) \,,	\end{aligned}\label{E4}
\end{equation}

\noindent where $\delta_a=\omega_a-\omega_d$ ($\delta_m=\omega_m-\omega_d$) is the detuning between the cavity (magnon) mode frequency and the drive field frequency. 
The dynamics of our system can be described by the Langevin equations

\begin{equation}
	\begin{aligned}
		&\frac{d}{dt}\hat{a}=(-i\delta_a-\frac{\kappa_a}{2})\hat{a}-ig_{ma}\hat{m}+\sqrt{\kappa_2}\epsilon_d \,, \\
		&\frac{d}{dt}\hat{m}=(-i\delta_m-\frac{\kappa_m}{2})\hat{m}-ig_{ma}\hat{a}-i2K\langle\hat{m}^\dagger\hat{m}\rangle\hat{m} \,.
	\end{aligned}\label{E5}
\end{equation}

Generally, the operators $\hat{a}$ and $\hat{m}$ can be decomposed into their semiclassical mean values and quantum fluctuation operators, i.e., $\hat{a} = a_s + \delta\hat{a}$ and $\hat{m} = m_s + \delta\hat{m}$. Upon reaching the steady state, we impose $da_s/dt = 0$ and $dm_s/dt = 0$:

\begin{equation}
	\begin{aligned}
		&0=(-i\delta_a-\frac{\kappa_a}{2})a_s-ig_{ma}m_s+\sqrt{\kappa_2}\epsilon_d \,, \\
		&0=(-i\delta_m-\frac{\kappa_m}{2})m_s-ig_{ma}a_s-i2K|m_s|^2m_s \,.
	\end{aligned}\label{E6}
\end{equation}

By combining the above two equations, we can obtain a cubic equation for $m_s$

\begin{equation}
	 (i\delta_m+\frac{\kappa_m}{2}+\frac{g_{ma}^2}{i\delta_a+\frac{\kappa_a}{2}}+i2K|m_s|^2)m_s=-\frac{ig_{ma}\sqrt{\kappa_2}\epsilon_d}{i\delta_a+\frac{\kappa_a}{2}}.\label{E7}
\end{equation}

Multiply this equation by its complex conjugate, we obtain

\begin{equation}
	[(\Omega+\Delta_m)^2+\Gamma^2]\Delta_m=cP_d \,,\label{bistability}
\end{equation}

\noindent with

\begin{equation}
	\begin{cases}
		\Omega=\delta_m-\frac{g_{ma}^2\delta_a}{\delta_a^2+\frac{\kappa_a^2}{4}} \,, \\
		\Gamma=-\frac{\kappa_m}{2}-\frac{g_{ma}^2\kappa_a}{2\delta_a^2+\frac{\kappa_a^2}{2}} \,,\\
		\Delta_m=2K|m_s|^2 \,,\\
		c=\frac{2\kappa_2K}{\hbar\omega_d}|\frac{g_{ma}}{i\delta_a+\frac{\kappa_a}{2}}|^2 \,.
	\end{cases}\label{E9}
\end{equation}

In our experiment, the coupling between the cavity mode $\hat{a}$ and the magnon mode $\hat{m}$ gives rise to two dressed modes $\hat{A}_\pm$ with eigenfrequencies given by

\begin{equation}
		\omega_\pm(\omega_m)=\frac{\omega_a+\omega_m}{2}\pm\sqrt{(\frac{\omega_a-\omega_m}{2})^2+g_{ma}^2}\label{dressed fre}
\end{equation}

Then we can obtain the frequency shift of the upper CMP branches $\Delta_+$ by combining Eq.~\eqref{bistability} and Eq.~\eqref{dressed fre}

\begin{equation}
	\begin{aligned}
		\Delta_+
		&=\omega_+(\omega_{m,f})-\omega_+(\omega_{m,i})\\
&=(\frac{\omega_a+\omega_{m,f}}{2}+\sqrt{\frac{(\omega_a-\omega_{m,f})^2}{4}+g_{ma}^2})-(\frac{\omega_a+\omega_{m,i}}{2}+\sqrt{\frac{(\omega_a-\omega_{m,i})^2}{4}+g_{ma}^2}) \,.\\
	\end{aligned}\label{E11}
\end{equation}

\noindent Here, $\omega_{m,i}$ and $\omega_{m,f}=\omega_{m,i}+\Delta_m$ are the magnon frequency of the initial state (before applying the drive field) and the final state (after applying the drive field). In our experiment, we observe the chiral frequency shift of the upper CMP branch $\Delta_+$.

\subsection{Cusp singularity in catastrophe theory}

The existence of multiple steady states originates from the singularities of multi-valued functions, which are naturally described by catastrophe theory. 
In the present work, the steady state solutions form a multi-valued manifold as functions of experimentally controllable parameters, making catastrophe theory the appropriate framework to classify and analyze the resulting bifurcation structure. 
In mathematics, catastrophe theory is a branch of bifurcation theory in the study of dynamical systems and can also be regarded as a special case of the more general singularity theory in geometry. 
Catastrophe theory can be understood as the real manifestation of the complex ADE singularity classification\cite{Arnold1985}, where the labels A, D, and E correspond to different Lie-algebraic types associated with the singularity.
Since catastrophe theory deals with maps $\mathbb{R}^n \to \mathbb{R}$, not all complex singularities can be realized in real parameter space.
Nevertheless, there exist seven fundamental types of structurally stable singularities in the real setting, which are summarized in Table~\ref{tab:Catastrophe}.

\begin{table}[h!]
	\centering
	\caption{The seven fundamental types of catastrophes showing unfoldings. The controllable parameters are denoted by $C_n$.}
	\begin{tabular}{cccc}
		\hline
		Name and symbol & \begin{tabular}{c}
			No. of control  \\
			parameters
		\end{tabular} & \begin{tabular}{c}
			No. of state  \\
			variables
		\end{tabular} & Standard potential function \\
		\hline
		Fold $A_2$ & $1$ & $1$ & $s^{3} + C_1 s $ \\
		Cusp $A_3$ & $2$ & $1$ & $s^{4} + C_2 s^2 + C_1 s$ \\
		Swallowtail $A_4$ & $3$ & $1$ & $s^{5} + C_3 s^3 + C_2 s^2 + C_1 s $ \\
		Butterfly $A_5$ & $4$ & $1$ & $s^{6} + C_4 s^4 + C_3 s^3 + C_2 s^2 + C_1 s$ \\
		Hyperbolic umbilic $D_{4}^+$ & $3$ & $2$ & $s_1^3 + s_2^3 + C_3 s_1 s_2 + C_2 s_2 + C_1 s_1$ \\
		Elliptic umbilic $D_{4}^-$ & $3$ & $2$ & $s_1^3 - s_1 s_2^2 + C_3 (s_1^2 + s_2^2) + C_2 s_2 + C_1 s_1$  \\
		Parabolic umbilic $D_{5}$ & $4$ & $2$ & $s_1^4 + s_1 s_2^2 + C_4 s_2^2 + C_3 s_1^2 + C_2 s_2 + C_1 s_1$ \\
		\hline
	\end{tabular}
	\label{tab:Catastrophe}
\end{table}

In our system, the steady state of $\Delta_m$ forms a complex surface $F(\Delta_m,\omega_d,P_d ) = 0$ which exhibits a bifurcation structure. 
Here, there are two control parameters, the pump frequency $\omega_d$ and power $P_d$, and one state variable $\Delta_m$. 
For a simple singularity, only a cusp-type singular point is admitted, and the system can be locally described by the corresponding standard form
\begin{equation}
		z^3 + z x + y = 0
\end{equation}
near the singular point at $(x,y,z) = (0,0,0)$.

Equation~\eqref{bistability}  gives the steady occupation of magnon under nonlinear Kerr effect and external driving, which gives a cubic equation of $\Delta_m$. 
This equation defines a surface
\begin{equation}
	F(\Delta_m,\omega_d,P_d) = \Delta_m^3 + 2 \Omega \Delta_m^2 + \left( \Omega^2 + \Gamma^2 \right) \Delta_m -c P_d = 0 \,.
\end{equation}
By introducing a transformation $\widetilde{\Delta}_m = \Delta_m - 2\Omega/3$, we can rewrite the hypersurface to a standard-like form:
\begin{equation}
	\widetilde{\Delta}_m^3 + f(\omega_d,P_d) \widetilde{\Delta}_m + g(\omega_d, P_d)= 0 \,.
\end{equation}
where $f(\omega_d,P_d) = \left(\Gamma^2 - \frac{1}{3}\Omega^2 \right)$, $g(\omega_d,P_d) = -\left( \frac{2}{27}\Omega^3 + \frac{2}{3}\Omega \Gamma^2-c P_d \right)$. 
The nonlinear coefficient $f(\omega_d,P_d)$ and $g(\omega_d,P_d)$ only shift the singular point from the original location $(0,0)$ to $\{(\omega_d,P_d)\in \mathbb{R}^2~|~f(\omega_d,P_d)=0\,,~g(\omega_d,P_d)=0\}$ and do not change the classification of the singularity. 
Therefore, the triple-root point of $\Delta_m$ remains a cusp singularity in $\mathbb{R}^2$.

The fold region corresponds to the parameter region where the steady-state equation admits three real solutions. For this to occur, the derivative condition
\begin{equation}
	\frac{\partial F}{\partial \Delta_m} = 3 \Delta_m^2 + 4 \Omega \Delta_m + (\Omega^2 + \Gamma^2) = 0\,,
\end{equation}
must have two distinct real roots, which requires the discriminant to be satisfied
\begin{equation}
	16 \Omega^2 - 12(\Omega^2 + \Gamma^2) \ge 0\,.
\end{equation}
The local extrema of this quadratic function are given by
\begin{equation}
	\Delta_{m,\pm} = \frac{1}{3}(-2 \Omega \pm \sqrt{ \Omega^2 - 3 \Gamma^2 } )\,,
\end{equation}
where $\Omega^2-3\Gamma^2 \ge 0$. The condition for three real steady-state solutions further requires that $F(\Delta_{m,+}) F(\Delta_{m,-}) \leq 0$, which yields the inequality
\begin{equation}
	c^2 P_d^2 + \frac{4}{27} \Gamma^2 (\Gamma^2 + \Omega^2) + \frac{4}{27} c P_d \Omega (9 \Gamma^2 + \Omega^2) \leq 0 \,,
\end{equation}
where $F(\Delta_{m,+}) F(\Delta_{m,-}) = 0$ defines the boundary of the fold region.

\begin{figure}[!h]
	\centering
	\includegraphics[width=0.9\linewidth]{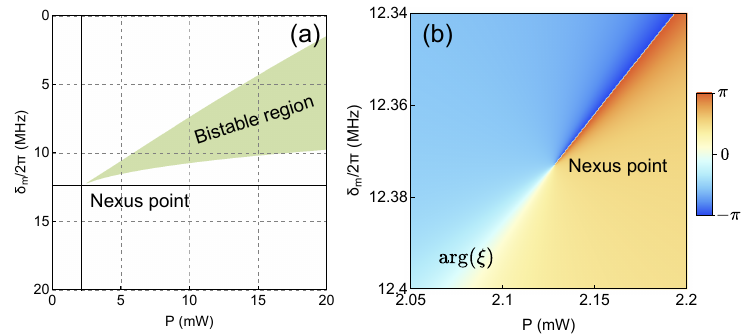}
	\caption{The nexus point and the corresponding singularity of Sylvester determinant vector.
		(a) The nexus points and the associated bistable region under weak driving.
		(b) In weak driving regime, the nexus point corresponds to the singularity of Sylvester determinant vector.
		Parameters used here are $\omega_m/2\pi = 8.184$ GHz,  $\omega_a/2\pi = 8.246$ GHz, $\kappa_m/2\pi=1.01$ MHz, $\kappa_2/2\pi = 2.97$ MHz, $\kappa_a/2\pi = 6.36$ MHz, $g_{ma}/2\pi = 32.65$ MHz, $K/2\pi = 30$ nHz.}
	\label{fig:singularity}
\end{figure}

A cusp point, being the coalescence of the two fold lines, is often referred to as a singularity nexus \cite{Zhou2023NC}. 
In this experimental study, we focus only on the physics in the weak-driving region. 
Figure~\ref{fig:singularity}(a) shows the resulting bistable region (bounded by $F(\Delta_{m,+}) F(\Delta_{m,-})=0$) and the location of the nexus point in the weak-driving regime.

\subsection{Sylvester determinant criterion for the cusp singularity nexus}

The triple-root point can be seen as a singularity by using Sylvester determinant vectors\cite{Gelfand1994}. 
For a given cubic equation:
\begin{equation}
	f(x,y,z) = a_3(x,y) z^3 + a_2(x,y) z^2 + a_1(x,y) z + a_0(x,y) = 0\,,
\end{equation}
if this polynomial has a triple-root point, it can be written as
\begin{equation}
	f(x,y,z) = a_3(x_0,y_0)(z-z_0)^3 = 0 \,.
\end{equation}
The triple point solution gives a confinement: $f(x_0,y_0,z_0) = \partial_z f(x,y,z)|_{(x_0,y_0,z_0)} = \partial_z^2 f(x,y,z)|_{(x_0,y_0,z_0)} = 0$ and $\partial_z^3 f(x_0,y_0,z_0) \neq 0$. 
Here we write down these polynomial confinements:
\begin{align}
	p_0 &= a_3(x,y) z^3 + a_2(x,y) z^2 + a_1(x,y) z + a_0(x,y) = 0\,, \\
	p_1 &= 3a_3(x,y) z^2 + 2a_2(x,y) z + a_1(x,y) = 0\,, \\
	p_2 &= 6a_3(x,y) z + 2a_2(x,y) = 0\,,
\end{align}
the Sylvester matrix of $p_0(z) = 0 $ and $p_1(z)=0$ is
\begin{equation}
	\mathrm{Syl}[p_0,p_1] = \left(\begin{matrix}
		a_3 & a_2 & a_1 & a_0 & 0 \\
		0 & a_3 & a_2 & a_1 & a_0 \\
		3a_3 & 2a_2 & a_1 & 0 & 0 \\
		0 & 3a_3 & 2a_2 & a_1 & 0 \\
		0 & 0 & 3a_3 & 2a_2 & a_1 \\
	\end{matrix} \right) \,.
\end{equation}
The Sylvester matrix must have one zero eigenvalue with eigenvector $[z_0^4,z_0^3,z_0^2,z_0,1]$ where $z_0$ is the common root of $p_0(z_0)=0$ and $p_1(z_0)=0$. 
Then, $\det(\mathrm{Syl}[p_0,p_1]) = \prod_{j=1}^5 \lambda_j = 0$ where $\lambda_j$ is the eigenvalue of Sylvester matrix. 
Similarly, we can also write down the Sylvester matrix of $p_0$ and $p_2$:
\begin{equation}
	\mathrm{Syl}[p_0,p_2] = \left(\begin{matrix}
		a_3 & a_2 & a_1 & a_0 \\
		6a_3 & 2a_2 & 0 & 0 \\
		0 & 6a_3 & 2a_2 & 0 \\
		0 & 0 & 6a_3 & 2a_2 \\
	\end{matrix} \right) \,.
\end{equation}

To locate the cusp singularity (nexus) in the two-dimensional parameter space, we construct a complex vector field $\xi$ whose phase $\arg(\xi)$ becomes singular exactly at the triple-root point. 
Specifically, while $p_0$ and $p_1$ share a common root at the triple point, the combination of the Sylvester determinants of $(p_1,p_2)$ and $(p_0,p_2)$ provides a robust two-component order parameter; the simultaneous vanishing of both determinants signals the nexus. 
Thus, the winding number of $\arg(\xi)$ along a closed loop serves as a topological invariant distinguishing encircling from non-encircling paths.
The nexus point can be seen as the singularity of the complex vector (any two of $\mathrm{Syl}[p_m,p_n]$ but $m\neq n$):
\begin{equation}
	\xi = \det(\mathrm{Syl}[p_1,p_2]) + i~\det(\mathrm{Syl}[p_0,p_2])\,,
\end{equation}
and we can use a winding number of Sylvester determinant vector:
\begin{equation}
	n_{\mathrm{nexus}} = \frac{1}{2\pi} \oint \nabla\mathrm{arg}(\xi) \cdot \mathrm{d}\mathbf{r} \,,
\end{equation}
where $\mathbf{r} = (x,y)$ corresponds to the parameter space $(\omega_d, P_d)$. 
In Figure~\ref{fig:singularity}(b), we show the distribution of $\mathrm{arg}(\xi)$ and find the singularity which corresponds to the triple-root solution. 
In our experiment, we will obtain $n_{\mathrm{nexus}}=1$ if the loop encircles the singularity nexus and $n_{\mathrm{nexus}}=0$ if the loop does not encircle the singularity nexus.

\section{Experimental setup and parameters}

\subsection{Measurement method}\label{S1}
\begin{figure}[!h]
	\centering
	\includegraphics[width=0.8\textwidth]{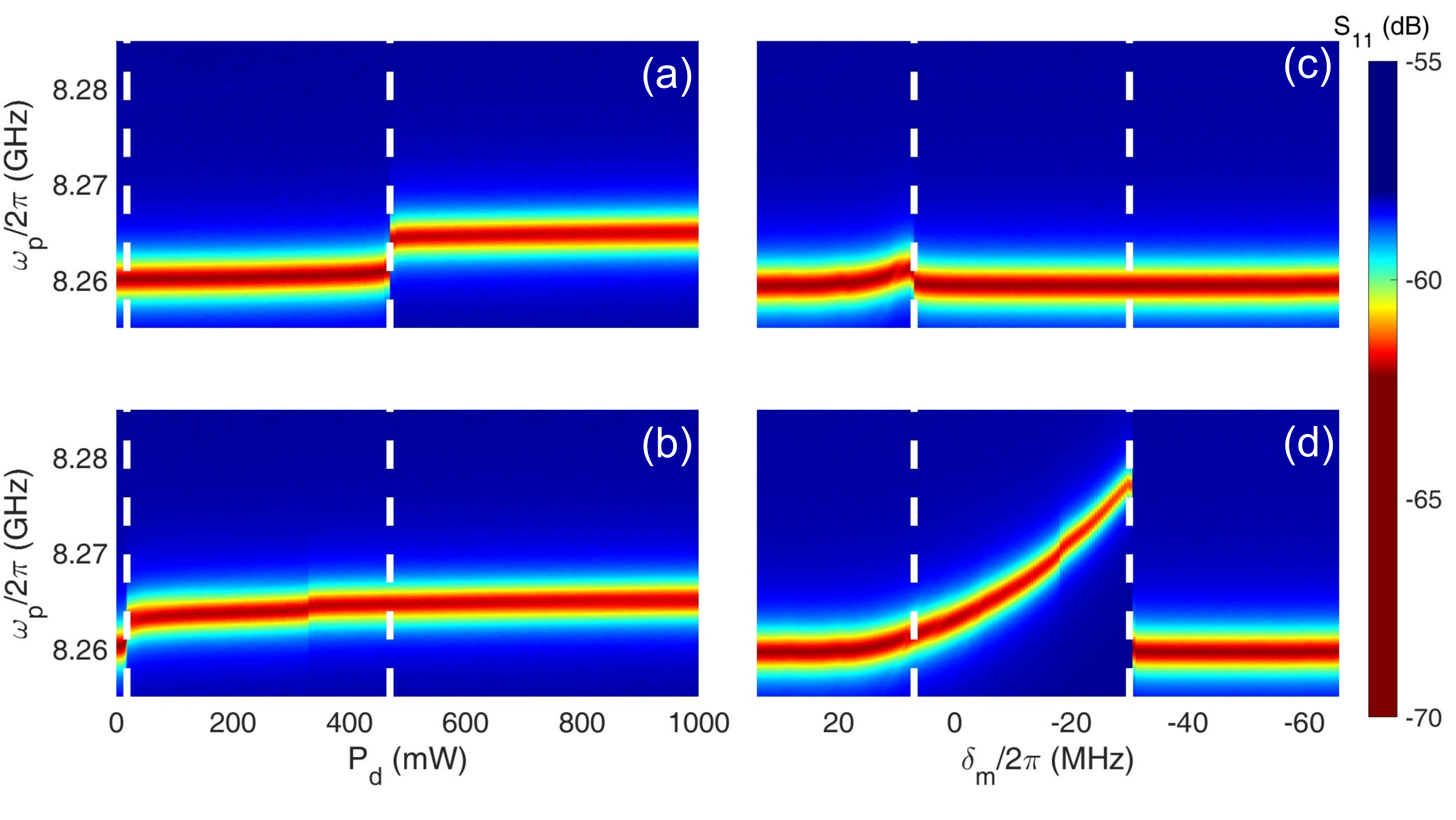}
	\caption{(a) and (b) are the reflection spectra versus the probe signal frequency $\omega_p$ and the drive power $P_d$, where the detuning between the magnon mode and the drive field is fixed at  $\delta_m/2\pi=1.0\ \mathrm{MHz}$. 
    The drive power is swept  forward in (a) and backward in (b). 
    (c) and (d) are the reflection spectra versus the probe signal frequency $\omega_p$ and the detuning $\delta_m$, where the drive power is fixed at $P_d\approx100.0 \text{ mW}$. 
    The frequency detuning is swept forward in (c) and backward in (d). 
    The vertical white dash lines mark the frequency abruptly shifts of the drive power and the frequency detuning.}
	\label{Bistable spectrum}
\end{figure}

In this system, the frequencies of the cavity-magnon polaritons (CMPs) are directly measured by scanning the reflection spectrum.
In our experimental configuration, a microwave drive field generated by a signal source is boosted via a high-power amplifier and coupled into the system through Port 2. 
The subsequent nonlinear response is monitored by recording the reflection spectra at Port 1 using a vector network analyzer (VNA), from which the CMP frequency shift $\Delta_{+}$ is subsequently derived. 
Here, the power of the probe signal is -20~dBm, while the drive signal power exceeds 0~dBm. 
This setup ensures the probe signal does not affect the CMP frequency significantly, thus making our obtained CMP frequency credible. 
In our experiment, we focus on the upper-branch CMP. 
For instance, Fig.~\ref{Bistable spectrum} clearly illustrates the frequency shift of the upper-branch CMP, which indicates the presence of bistability.

In Fig.~\ref{Bistable spectrum}, the detuning $\delta_m$ is defined as $\delta_m=\omega_m-\omega_d$, where $\omega_m$ is the frequency of the magnon mode and $\omega_d$ is the drive-field frequency. 
The reflection spectra in Fig.~\ref{Bistable spectrum}(a) and (b) are obtained by scanning the drive power $P_d$ forward and backward, respectively. 
Figs.~\ref{Bistable spectrum}(c) and (d) present the reflection spectra obtained by scanning the frequency detuning $\delta_m$ backward and forward, respectively. 
The vertical white dashed lines in Fig.~\ref{Bistable spectrum}(a) and (b) mark the frequency abrupt shifts due to changes in drive power, while in Fig.~\ref{Bistable spectrum}(c) and (d), they mark the abrupt shifts in frequency detuning. 
When scanning the drive power $P_d$ in forward direction, the reflection dip (corresponding to the upper-branch CMP frequency) abruptly shifts at $P_d\approx 470.0~\text{mW}$. 
Meanwhile, when scanning the drive power $P_d$ in backward direction, the reflection dip abruptly shifts at $P_d\approx 18.0~\text{mW}$. 
When scanning the detuning $\delta_m$ in forward direction, the reflection dip exhibits an abrupt shift at $\delta_m/2\pi=7.0~\text{MHz}$. 
Conversely, when scanning the detuning $\delta_m$ in backward direction, the reflection dip exhibits an abrupt shift at $\delta_m/2\pi=-30.0~\text{MHz}$. 
These observations are characteristic of bistable behaviour.

\begin{figure}[!h]
	\centering
	\includegraphics[width=0.8\textwidth]{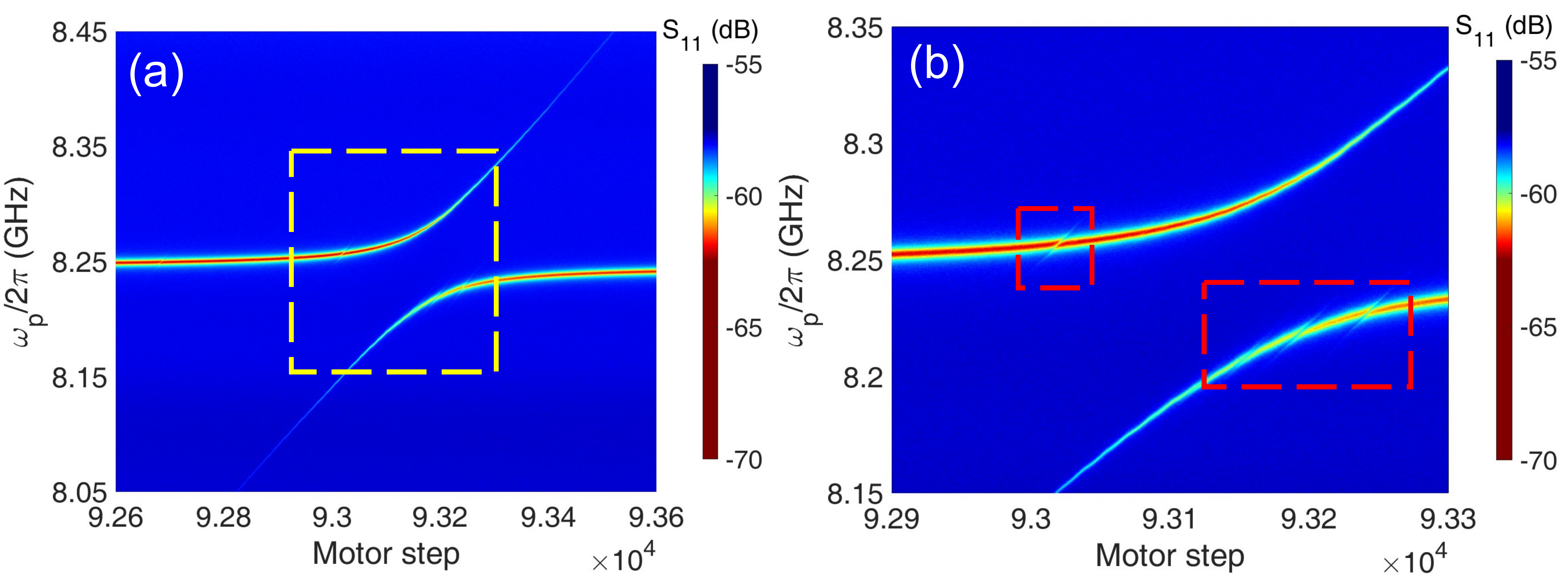}
	\caption{(a) The experiment reflection spectra of the cavity-magnon polariton versus the probe signal frequency and the external bias magnetic field. 
    (b) Zoomed-in reflection spectra from the yellow dashed box in (a). Redundant modes in the YIG sphere are marked by red rectangular boxes.}
	\label{Redundant modes}
\end{figure}

Beyond the Kittel mode, other modes in the YIG sphere can be observed. 
As shown in Fig.~\ref{Bistable spectrum}(b) and (d), there are two extra frequency abrupt shifts. 
On the other side, the redundant modes are also observed in the reflection spectra across varying external bias magnetic field strengths. 
In Fig.~\ref{Redundant modes}(b), we mark the redundant modes induced anticrossing with red dashed rectangular boxes. 
The side effects of the redundant modes will cause the difference between the experimental and simulation results. 
To mitigate interference from spurious modes of the YIG sphere, the magnon frequency is tuned to $\omega_m/2\pi = 8.184~\text{GHz}$. 
This results in the formation of upper and lower CMP branches at frequencies of approximately $8.260~\text{GHz}$ and $8.170~\text{GHz}$, respectively. 
By biasing the drive frequency $\omega_{d}$ near the lower branch resonance $\omega_{-}$, we can selectively probe the frequency shift of the upper branch, $\Delta_{+}$. 
This experimental configuration ensures the high-fidelity measurement and recording of $\Delta_{+}$ variations within the system.\par

The drive microwave signal is amplified by a power amplifier, which make it difficult to accurately determine the drive power. 
Here, we incorporate the power estimation into the Kerr coefficient, treating it as an effective value in this experiment.

\subsection{Parameter extraction}\label{S2}
The parameters of our experimental system are determined by fitting the reflection spectrum $\rm S_{11}$ curve. 
Theoretically, the $\rm S_{11}$ spectra can be derived from input-output theorm. \par

The $\rm S_{11}$ spectrum of one oscillator A can be written as

\begin{equation}
	\rm S_{11}=20\lg(|1-\frac{\kappa_{probe}}{-i(\omega-\omega_A)+\frac{\kappa_A}{2}}|).\label{E1}
\end{equation}

The $\rm S_{11}$ spectrum of two coupled oscillators A and B can be written as

\begin{equation}
	\rm S_{11}=20\lg(|1-\frac{\kappa_{probe}}{-i(\omega-\omega_A)+\frac{\kappa_A}{2}+\frac{g_{AB}^2}{-i(\omega-\omega_B)+\frac{\kappa_B}{2}}}|).\label{E2}
\end{equation}

\noindent Here, $\omega_{A(B)}$ and $\kappa_{A(B)}$ are the resonance frequency and decay rate of oscillator A(B), respectively. 
$g_{AB}$ is the coupling strength between oscillators A and B, $\rm \kappa_{probe}$ is the decay rate introduced by the probe port on oscillator A. \par

\begin{figure}[!h]
	\centering
	\includegraphics[width=0.8\textwidth]{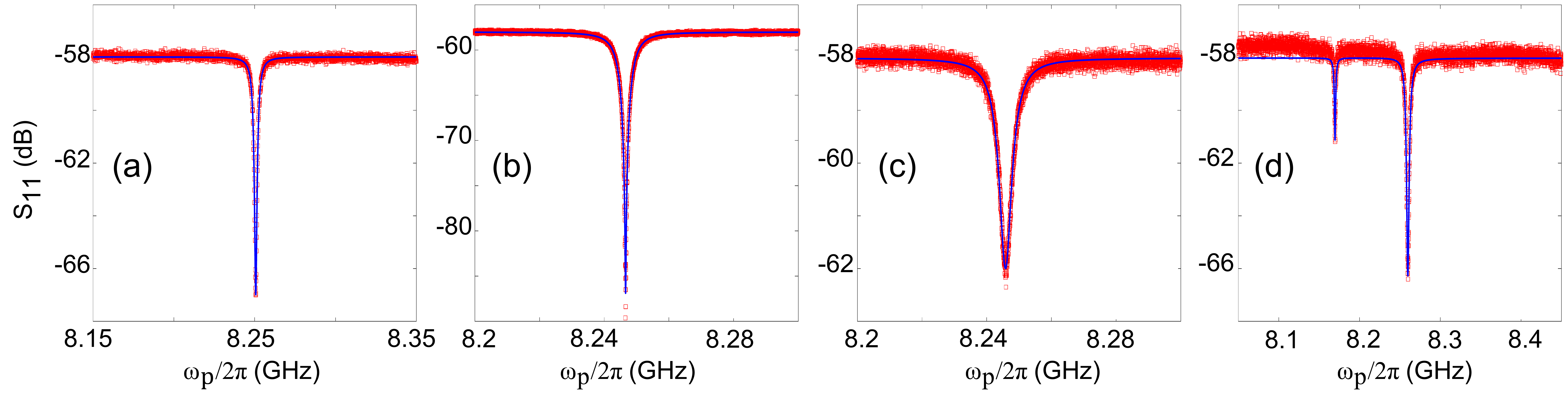}
	\caption{The fitting results used to obtain the parameters of our experimental system. 
    (a)-(c): The fitting results of the cavity mode. 
    Here, we extract the intrinsic dissipation rate $\kappa_{int}$ of the cavity mode from (a), the dissipation rate $\kappa_2$ introduced by Port 2 from (b), and the resonant frequency $\omega_a$ of the cavity mode as well as the the dissipation rate $\kappa_1$ introduced by Port 1 are obtained from (c). 
    (d) The fitting result of the cavity-magnon polariton.
    Here, we obtain the values of the cavity-magnon coupling strength $g_{ma}$, the resonant frequency $\omega_m$ and the dissipation rate $\kappa_m$ of the magnon mode.}
	\label{Parameters fitting}
\end{figure}

Fitting measured spectra of a one-port cavity with Eq.~\eqref{E1}, we can obtain the parameters of this cavity, including the frequency of cavity mode $\omega_a$, the dissipation rates introduced by two ports $\kappa_1$, $\kappa_2$ and the intrinsic dissipation rate of the cavity $\kappa_{int}$. 
Based on these parameters, we can obtain the cavity-magnon coupling strength $g_{ma}$ and parameters of the magnon mode by fitting the reflection spectrum of the coupled system with Eq.~\eqref{E2}, including the frequency  $\omega_m$ and the dissipation rate $\kappa_m$ of the magnon mode. 
Accordingly, we can extract the parameters of our experimental system from the data shown in Fig.~\ref{Parameters fitting}, as presented in Table~\ref{Definitions and meaning of symbols}.

\begin{table}[!h]
		\begin{tabular}{|c|c|c|}
			\hline
			Quantity & Symbol & Expression\\
			\hline
			Frequency of cavity mode & $\omega_a/2\pi$ & 8.246~GHz\\
			\hline
			Frequency of magnon mode & $\omega_m/2\pi$ & 8.184~GHz\\
			\hline
			Intrinsic dissipation rate of cavity mode& $\kappa_{int}/2\pi$ & 2.303~MHz\\
			\hline
			Dissipation rate introduced by probing port (Port 1) & $\kappa_1/2\pi$ & 1.087~MHz\\
			\hline
			Dissipation rate introduced by driving port (Port 2)& $\kappa_2/2\pi$ & 2.974~MHz\\
			\hline
			Intrinsic dissipation rate of magnon mode& $\kappa_m/2\pi$ & 1.011 MHz\\
			\hline
			Coupling strength between cavity mode and magnon mode & $g_{ma}/2\pi$ & 32.649~MHz\\
			\hline
			Additional attenuator &    & 58.009~dB\\
			\hline
		\end{tabular}
	\caption{Definitions and meaning of symbols}
	\label{Definitions and meaning of symbols}
\end{table}

\section{Experimental bistable region and the nexus location}\label{S4}

\begin{figure}[!h]
	\centering
	\includegraphics[width=0.8\textwidth]{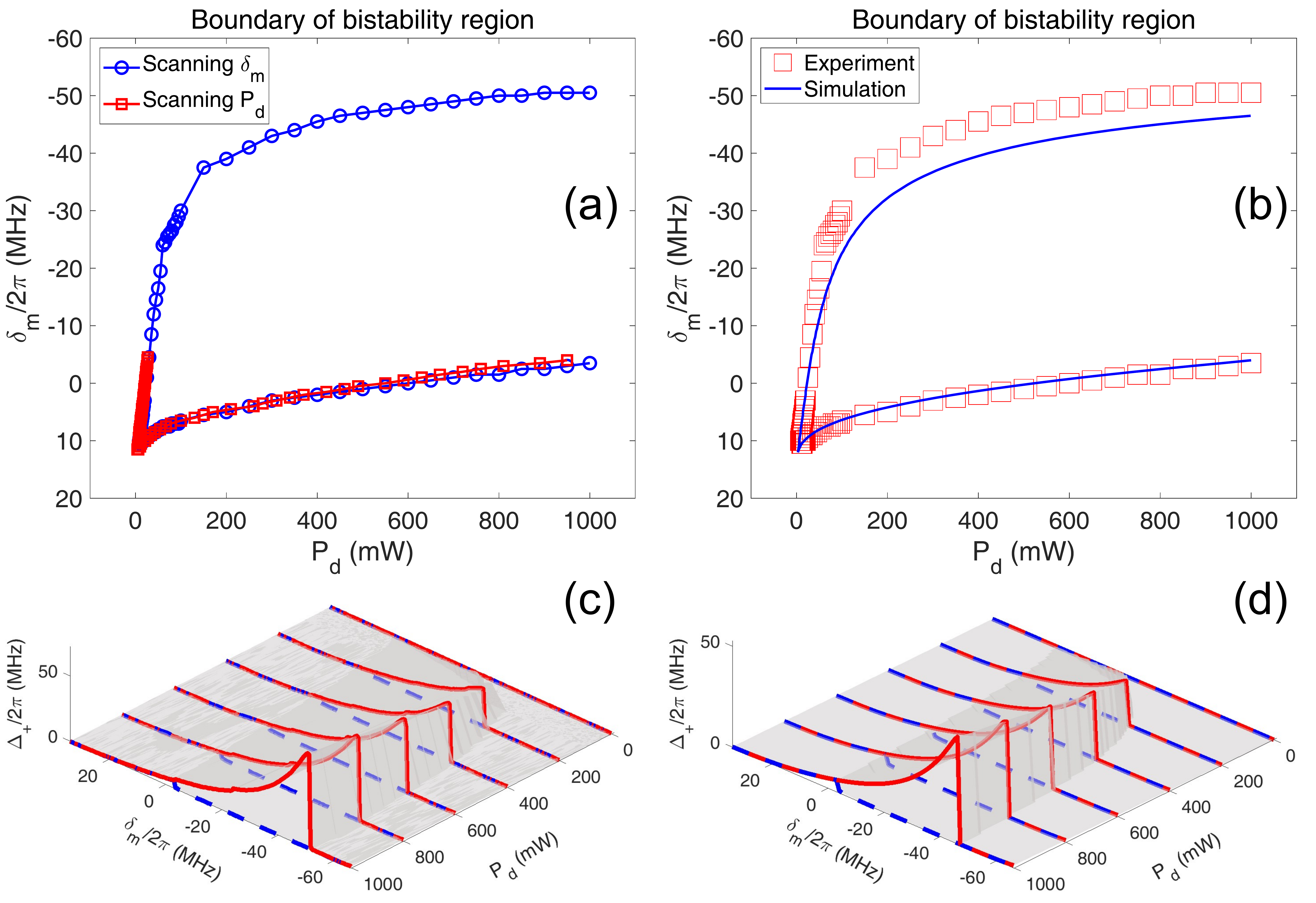}
	\caption{(a) Overlapping boundary lines. 
    The red curves with square markers represent experimental data obtained by scanning drive power, while the blue curves with circle markers show experimental results from scanning frequency detuning. 
    (b) Boundary lines comparison: experimental results (red squares) versus theoretical results (blue lines) obtained by scanning frequency detuning. 
    (c) Experimental and (d) simulated frequency shift surfaces. 
    Red lines indicate frequency shifts as frequency detuning decreases, and blue dashed lines indicate frequency shifts as frequency detuning increases. 
    Simulations were performed with a Kerr coefficient of $K/2\pi=30.0~\text{nHz}$.}
	\label{Boundary and surface}
\end{figure}

As shown in Fig.~\ref{Bistable spectrum}, there are abrupt shifts when the drive power and frequency detuning are scanned in forward or backward direction. 
When we scan the drive power forward or backward, two abrupt shifts appear at appropriate drive power for a given frequency detuning. 
Changing the frequency detuning, we obtain two boundary lines composed of abruptly shifts at different frequency detunings, which delimit the bistable region of our system. 
The same result can be obtained by scanning the frequency detuning at various drive power. 
The boundary lines obtained by scaning drive power $P_d$ are coincident with those obtained by scaning frequency detuning $\delta_m$, as shown in Fig.~\ref{Boundary and surface}(a). 
We find that the experimental and the theoretical singularity nexus are at $(\delta_n/2\pi, P_n)=(12.0\ \mathrm{MHz}, 4.0\ \mathrm{mW})$ and $(\delta_n/2\pi, P_n)=(12.0\ \mathrm{MHz}, 3.0\ \mathrm{mW})$, respectively, as depicted in Fig.~\ref{Boundary and surface}(b).

There are differences in the bistable region boundary and the frequency shift surfaces between the experimental and the theoretical results, which is mainly caused by the redundant modes in the YIG sphere. 
When the frequency shift of the upper CMP branch, $\Delta_+$, is minimal, the system remains decoupled from the redundant modes. 
However, as $\Delta_+$ increases, the system overlaps with these redundant modes, which subsequently distorts the bistable behavior, as evidenced in Figs.~\ref{Bistable spectrum}(b) and (d) and Ref.\cite{Wang2018PRL}. 
These facts account for the high degree of congruence between our experimental data and theoretical predictions at low $\Delta_+$, as well as the observed deviations as the system enters the larger $\Delta_+$ regime in Fig.~\ref{Boundary and surface}. 
Based on this, we need to choose appropriate parameters in our experiment to minimize the side effects of these redundant modes. 
These parameters are shown in Table~\ref{Definitions and meaning of symbols}.

\section{Dynamical encirclement}

\subsection{Chiral state transfer by encircling the singularity nexus}\label{Sadd}

\begin{figure*}[hptb]
	\includegraphics[width=16cm]{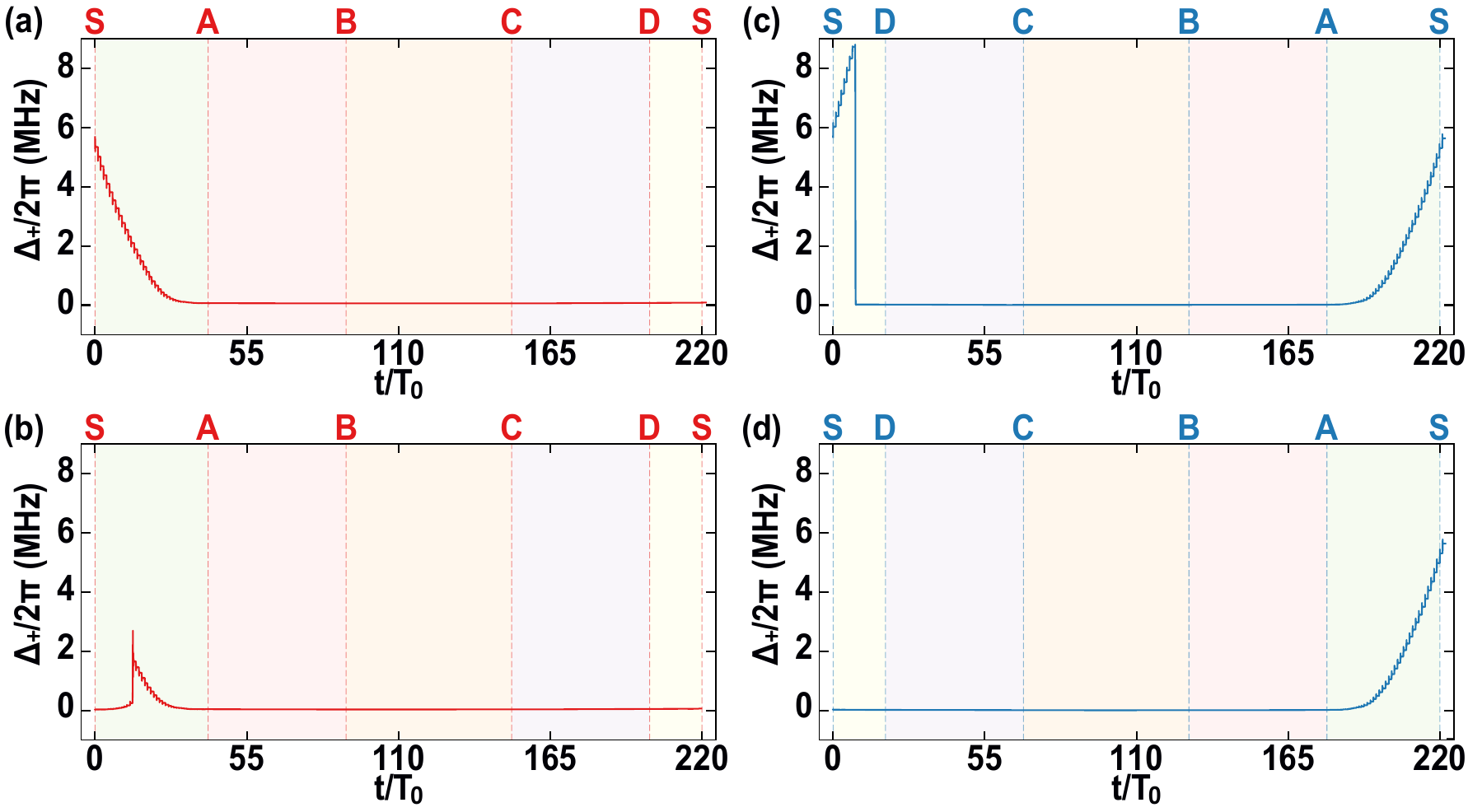}
	\caption{\label{figadd} Dynamic processes for chiral state transfer in different directions with $\rm T_0=2\mu s$. 
    (a) Dynamically encircling the singularity nexus starting from the state $|+\rangle$ on the higher-frequency surface in clockwise direction. 
    (b) Dynamically encircling the singularity nexus starting from the  state $|-\rangle$ on the lower-frequency surface in clockwise direction. 
    (c) Dynamically encircling the singularity nexus starting from the state $|+\rangle$ on the higher-frequency surface in counterclockwise direction. 
    (d) Dynamically encircling the singularity nexus starting from the state $|-\rangle$ on the lower-frequency surface in counterclockwise direction. 
    The upward and downward protrusions arise from oscillations induced by parameter variations during the evolution process.}
\end{figure*}

To verify that the dynamic encirclement of the singularity nexus induces chiral behavior, we numerically simulate quasi-steady-state evolutions along the closed rectangular loop in the $(\delta_m, P_d)$ plane as defined in the main text. 
As illustrated in Fig.~\ref{figadd}, the quasi-steady-state evolutions follow locally stable surfaces and undergoes transitions only at bistability boundaries, where direction-dependent switching occurs.
Consequently, when the loop encloses the singularity nexus, clockwise (CW) encirclement induces a transition from the lower-frequency surface to the higher-frequency surface, whereas counter-clockwise (CCW) encirclement only allows transitions from the higher-frequency surface to the lower-frequency surface.
This asymmetry dictates a chiral steady-state response: CW evolution drives both initial states, $\left\vert +\right\rangle $ and $\left\vert -\right\rangle $, toward the state $\left\vert -\right\rangle $ on the lower-frequency surface [see Figs.~\ref{figadd}(a) and (b)], while CCW evolution steers them toward the state $\left\vert +\right\rangle $ on the higher-frequency surface [see Figs.~\ref{figadd}(c) and (d)].
These numerical results confirm a chiral state transfer mechanism that the final state depends solely on the encirclement direction, regardless of the initial states. 
Notably, these numerical simulations replicate the experimental protocol, where oscillatory behaviors induced by parameter modulations manifest as continuous trajectories in Fig.~\ref{figadd}, accurately reflecting the quasi-steady dynamics of the system.

The numerically chiral dynamics originate from the unique landscape surrounding the singularity nexus, rather than from nonadiabatic transitions inherent to non-Hermitian dynamics.
In contrast to chirality induced by dynamically encircling exceptional points, which typically arises from the interplay between adiabatic evolutions and nonadiabatic transitions
\cite{Miri2019S,ozdemir2019parity,li2023exceptional,lu2025quantum,Wang2019OL,Zhang2019CP,Ho2024,Zhang2025OL,He2025PRL},
our mechanism is rooted in quasi-steady-state evolution along stable surfaces, coupled with direction-dependent switching at bistability boundaries.
Consequently, the chiral behaviors associated with the singularity nexus are inherently robust and stable,
which avoids the suppression of chiral behaviors due to accumulated dissipation over long-time non-Hermitian evolutions\cite{Hassan2017PRL,gao2025photonic}.

\subsection{Control experiments: loops without encircling the nexus}\label{S5}

To simplify the description of the parameter loops, we denote a closed rectangular loop as $(P_{\max}, P_{\min}, \delta_{\max}/2\pi, \delta_{\min}/2\pi)$, where the boundaries are determined by the extrema of the drive power $P_d$ and detuning $\delta_m$. 
In the main text, we primarily focus on loop L, defined by the parameters (50.0~mW, 0.0~mW, 34.0~MHz, -26.0~MHz), which encircles the singularity nexus and starts from the bistable region. 
Its evolution yields the chirality of the frequency shift $\Delta_+$. 

To further elucidate the role of the singularity nexus, we examine loops that do not enclose it. 
The evolution results along non-encircling loops serve as a critical baseline to distinguish nexus-induced chirality from other mechanisms. 
Specifically, we investigate five representative loops, denoted as $\rm L_1$, $\rm L_2$, $\rm L_3$, $\rm L_4$ and $\rm L_5$, whose geometric parameters are detailed in Table~\ref{Parameters of Loops}.

\begin{table}[!h]
		\begin{tabular}{|c|c|c|c|c|c|}
			\hline
			\multirow{2}{*}{Loop's name} & $P_{\max}$ & $P_{\min}$& $\delta_{\max}/2\pi$ & $\delta_{\min}/2\pi$ & Starting point\\
			 & (mW) & (mW)& (MHz) & (MHz)& (MHz,mW)\\
			\hline
			L & 50  & 0  & 34  & -26 & (-7, 50) \\
			\hline
			$\rm L_1$ & 400  & 200  & -6  & -26 & (26, 400)\\
			\hline
			$\rm L_2$ & 300  & 200  & 34  & 24 & (24, 200) \\
			\hline
			$\rm L_3$ & 400  & 200  & -16  & -56 & (-16, 200) \\
			\hline
			$\rm L_4$ & 400  & 200  & 24  & -16 & (-16, 200)\\
			\hline
			$\rm L_5$ & 400  & 200  & 24  & -66 & (-21, 400)\\
			\hline
		\end{tabular}
		\caption{Parameters of loops.}
		\label{Parameters of Loops}
\end{table}

\begin{figure}[!h]
	\centering
	\includegraphics[width=1\textwidth]{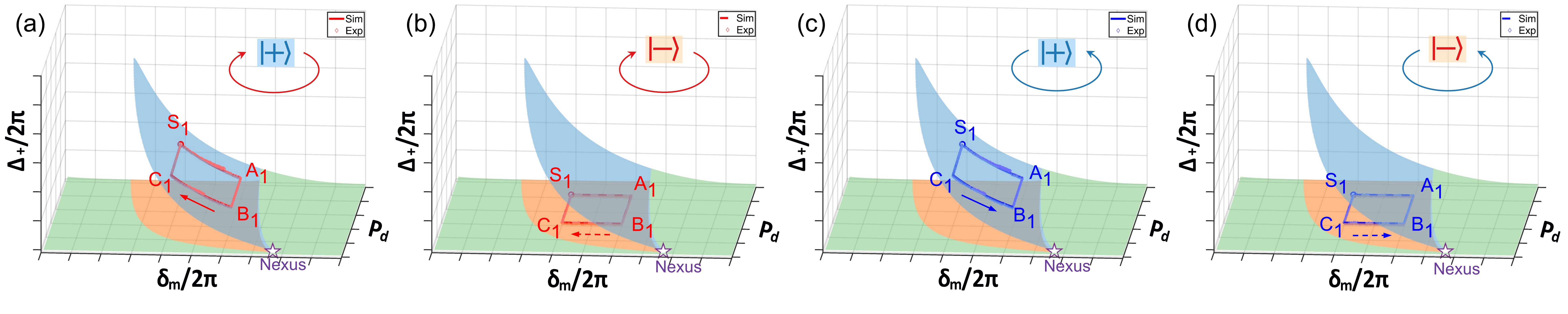}
	\caption{Evolutionary results for loop $\rm L_1$ exhibiting no chirality. 
    The loop crosses no bistability boundaries, exhibiting no discernible chirality for both clockwise and counter-clockwise directions.}
	\label{Loop1}
\end{figure}

\begin{figure}[!h]
	\centering
	\includegraphics[width=0.5\textwidth]{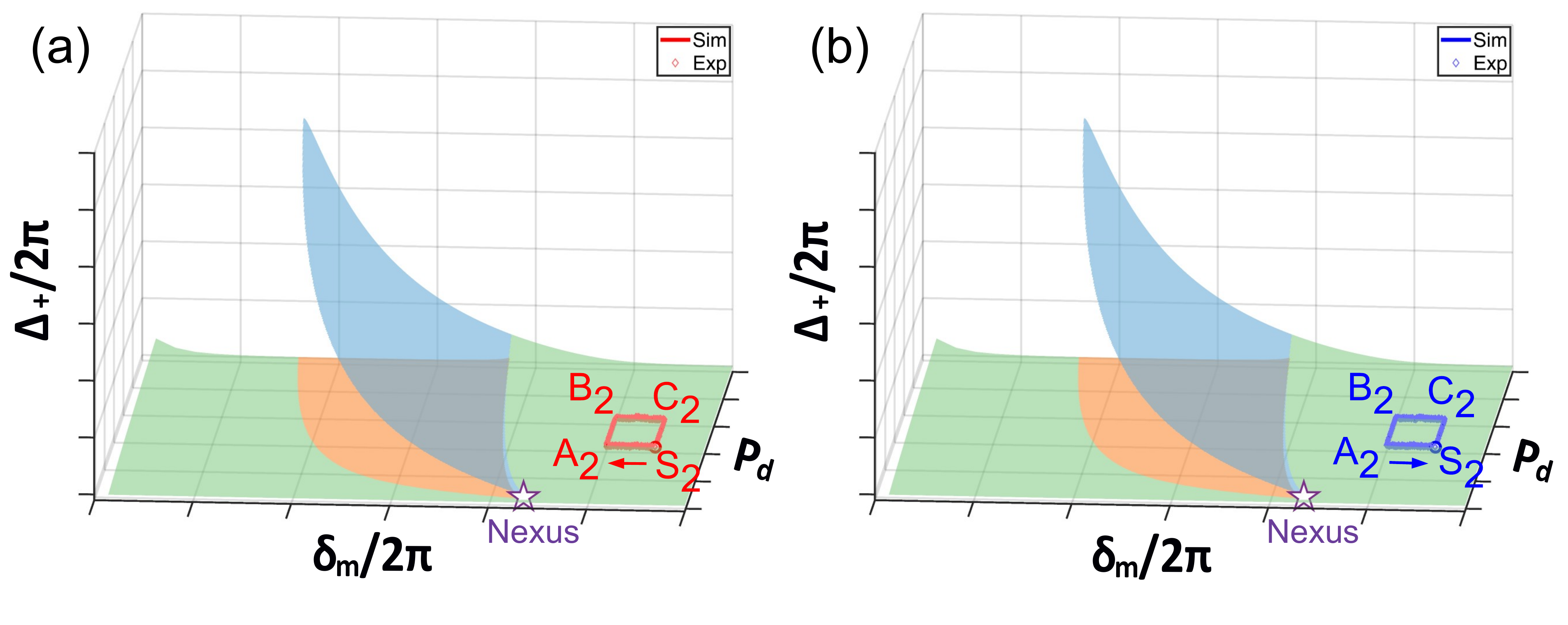}
	\caption{Evolutionary results for loop $\rm L_2$ exhibiting no chirality. 
    The loop is confined to the monostable regime and crosses no bistability boundaries, exhibiting no discernible chirality for both clockwise and counter-clockwise directions.}
	\label{Loop2}
\end{figure}

\begin{figure}[!h]
	\centering
	\includegraphics[width=1\textwidth]{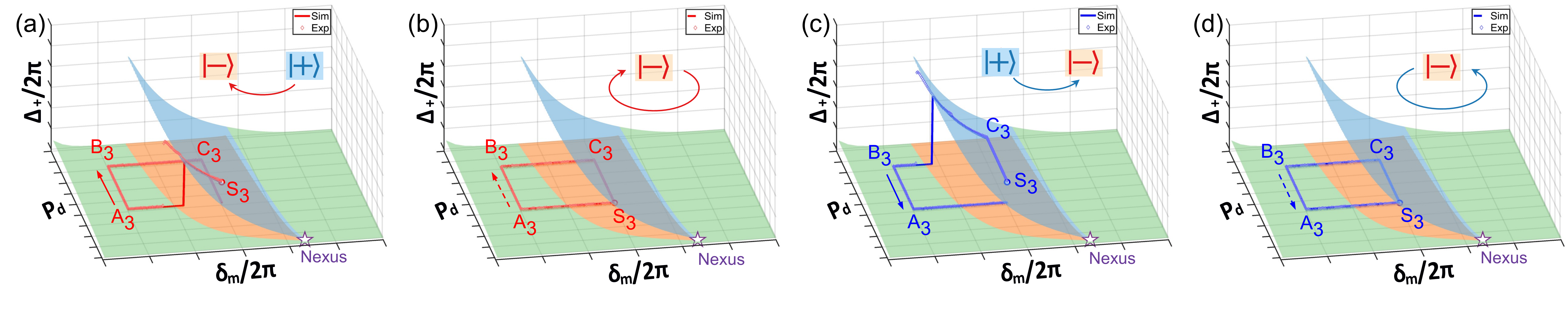}
	\caption{Evolutionary results for loop $\rm L_3$ exhibiting partial chirality. 
    The parameter loop crosses the bistability boundaries twice, leading to asymmetric state-transfer behavior. 
    The observed discrepancy between experimental data and numerical simulations is attributed to interference from the redundant modes discussed previously.}
	\label{Loop3}
\end{figure}

\begin{figure}[!h]
	\centering
	\includegraphics[width=1\textwidth]{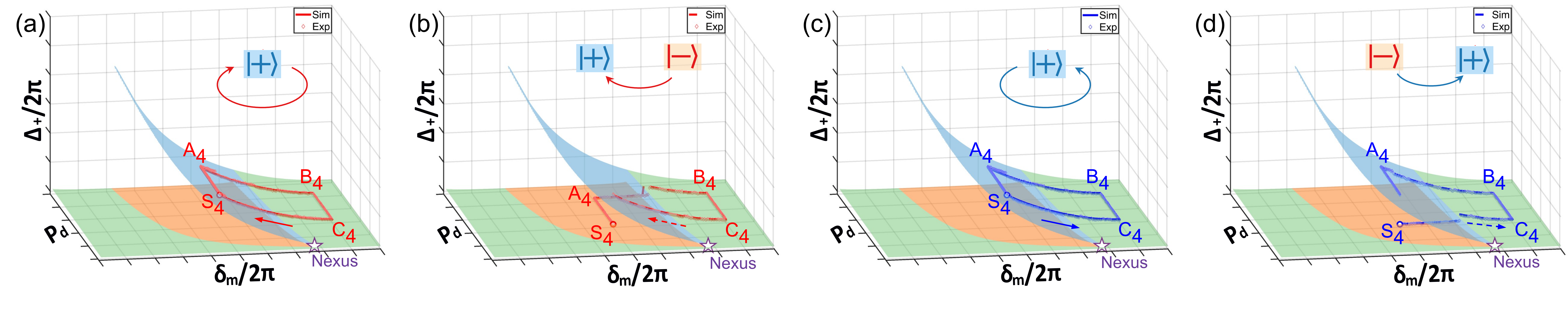}
	\caption{Evolutionary results for loop $\rm L_4$ exhibiting partial chirality. 
    The parameter loop crosses the bistability boundaries twice, leading to asymmetric state-transfer behavior. 
    The observed discrepancy between experimental data and numerical simulations is attributed to interference from the redundant modes discussed previously.}
	\label{Loop4}
\end{figure}

\begin{figure}[!h]
	\centering
	\includegraphics[width=1\textwidth]{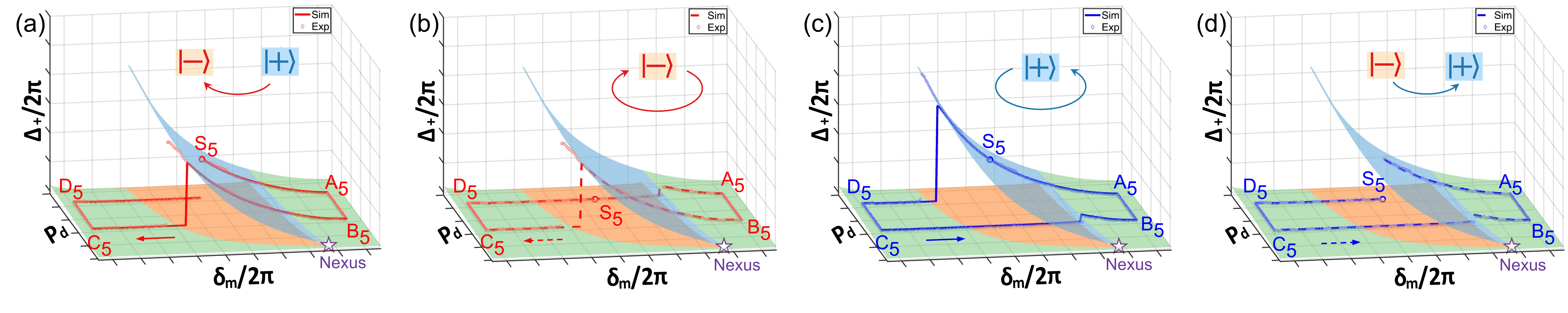}
	\caption{Evolutionary results for loop $\rm L_5$ exhibiting full chirality. 
    The parameter loop crosses the bistability boundaries four times, resulting in a deterministic, chiral steady-state response regardless of the initial state. 
    The observed discrepancy between experimental data and numerical simulations is attributed to interference from the redundant modes discussed in the main text.}
	\label{Loop5}
\end{figure}

The starting points for the five loops, denoted as $S_1$ through $S_5$, are distributed across different coordinates in the parameter space (as detailed in Table~\ref{Parameters of Loops}). 
Specifically, we define these coordinates as $S_1(\delta_{1,\min}/2\pi, P_{1,\max})$, $S_2(\delta_{2,\max}/2\pi, P_{2,\min})$, $S_3(\delta_{3,\max}/2\pi, P_{3,\min})$, $S_4(\delta_{4,\min}/2\pi, P_{4,\min})$, and $S_5(\delta_{5,0}/2\pi, P_{5,\max})$. 
Under these configurations, none of the loops encircles the singularity nexus. 
The corresponding evolutionary results are presented in Figs.~\ref{Loop1}, \ref{Loop2}, \ref{Loop3}, \ref{Loop4} and \ref{Loop5}, respectively. 
In these figures, red (blue) solid lines represent the clockwise (counter-clockwise) evolution starting from the higher-frequency surface state $|+\rangle$, while red (blue) dashed lines denote the clockwise (counterclockwise) evolution start from the lower-frequency surface state $|-\rangle$.

The evolutionary dynamics along these loops can be categorized into three distinct cases. 
The first is fully chiral case, exemplified by loops $\rm L_5$ here and $\rm L$ in the main text, where identical initial states evolve toward different final states in different evolutionary directions. 
The second is non-chiral case, represented by loops $\rm L_1$ and $\rm L_2$, where the initial state will evolve to itself regardless of evolutionary directions.
The third is partially chiral case, observed in loops $\rm L_3$ and $\rm L_4$, which is characterized by asymmetric state transfer. 
In this case, while a specific initial state may converge to the same final state regardless of the direction, the reverse evolution is inhibited, indicating a breakdown of time-reversal symmetry.

Based on these evolutionary processes and results, we classify the investigated loops based on the criteria summarized in Table~\ref{Classification of Loops}.

\begin{table}[!h]
	\begin{tabular}{|c|c|c|c|}
		\cline{1-4}
		$T_b$ &  Loop's name & $ n_{\rm nexus}$ & Chirality \\
		\cline{1-4}
		\multirow{2}{*}{0} & $\rm L_1$ & \multirow{2}{*}{0} & None  \\
		\cline{2-2}\cline{4-4}
		& $\rm L_2$  &  & None\\
		\cline{1-4}
		\multirow{3}{*}{2}  & L   & 1 & Full\\
		\cline{2-4}
		& $\rm L_3$ & \multirow{3}{*}{0} & Partial \\
		\cline{2-2}\cline{4-4}
		& $\rm L_4$  &  & Partial \\
		\cline{1-2}\cline{4-4}
		4 & $\rm L_5$ &  & Full \\
		\cline{1-4}
	\end{tabular}
	\caption{Classification of Loops.}
	\label{Classification of Loops}
\end{table}

For convenience,  we define $T_{b}$ as the total number of intersections between a given parameter loop and the bistability boundaries. 
As demonstrated in the preceding figures and tables, full chirality is exclusively attained in two scenarios: loop $\rm L$, which encloses the singularity nexus, and loop $\rm L_5$, which traverses the bistability boundaries four times ($T_b = 4$) without encircling the nexus. 
In contrast, partial chirality is observed in loops $\rm L_3$ and $\rm L_4$, characterized by two boundary crossings ($T_b = 2$) in the absence of singularity nexus encirclement. 
Finally, loops that do not intersect the bistability boundaries, such as $\rm L_1$ and $\rm L_2$ ($T_b = 0$), remain fundamentally non-chiral.

\subsection{Determinism of the nexus-encirclement-induced chirality}\label{S6}

\begin{table}[!h]
		\begin{tabular}{|c|c|c|c|c|c|}
			\hline
			\multirow{2}{*}{Vertices's name} & Coordinates & \multirow{2}{*}{Vertices's name} & Coordinates\\
			 & (MHz,mW) & &  (MHz,mW)\\
			\hline
			$\rm S_6$ & (-16, 500) & $\rm S_7$ & (3, 50)\\
			\hline
			$\rm A_6$ & (24, 500)  & $\rm A_7$ & (34, 50)\\
			\hline
			$\rm B_6$ & (24, 400)  & $\rm B_7$ & (34, 0)\\
			\hline
			$\rm C_6$ & (-16, 400) & $\rm C_7$ & (-6, 0)\\
			\hline
			$\rm D_6$ & (-16, 300) & $\rm D_7$ & (-6, 50)\\
			\hline
			E & (24, 300) & $\rm S_8$ & (-7, 40)\\
            \hline
            F & (24, 1) & $\rm A_8$ & (34, 40)\\
			\hline
			G & (-16, 1) & $\rm B_8$ & (34, 0)\\
			\hline
			H & (-16, 200) & $\rm C_8$ & (-26, 0)\\
			\hline
			I & (-26, 200) & $\rm D_8$ & (-26, 40)\\
			\hline
			J & (-26, 400)\\
			\cline{1-2}
			K & (-46, 400)\\
            \cline{1-2}
			L & (-46, 500)\\
			\cline{1-2}
		\end{tabular}
		\caption{Parameters of loop $\rm L_6$, $\rm L_7$ and $\rm L_8$.}
		\label{Parameters of Loops678}
\end{table}

\begin{figure}[!h]
	\centering
	\includegraphics[width=0.75\textwidth]{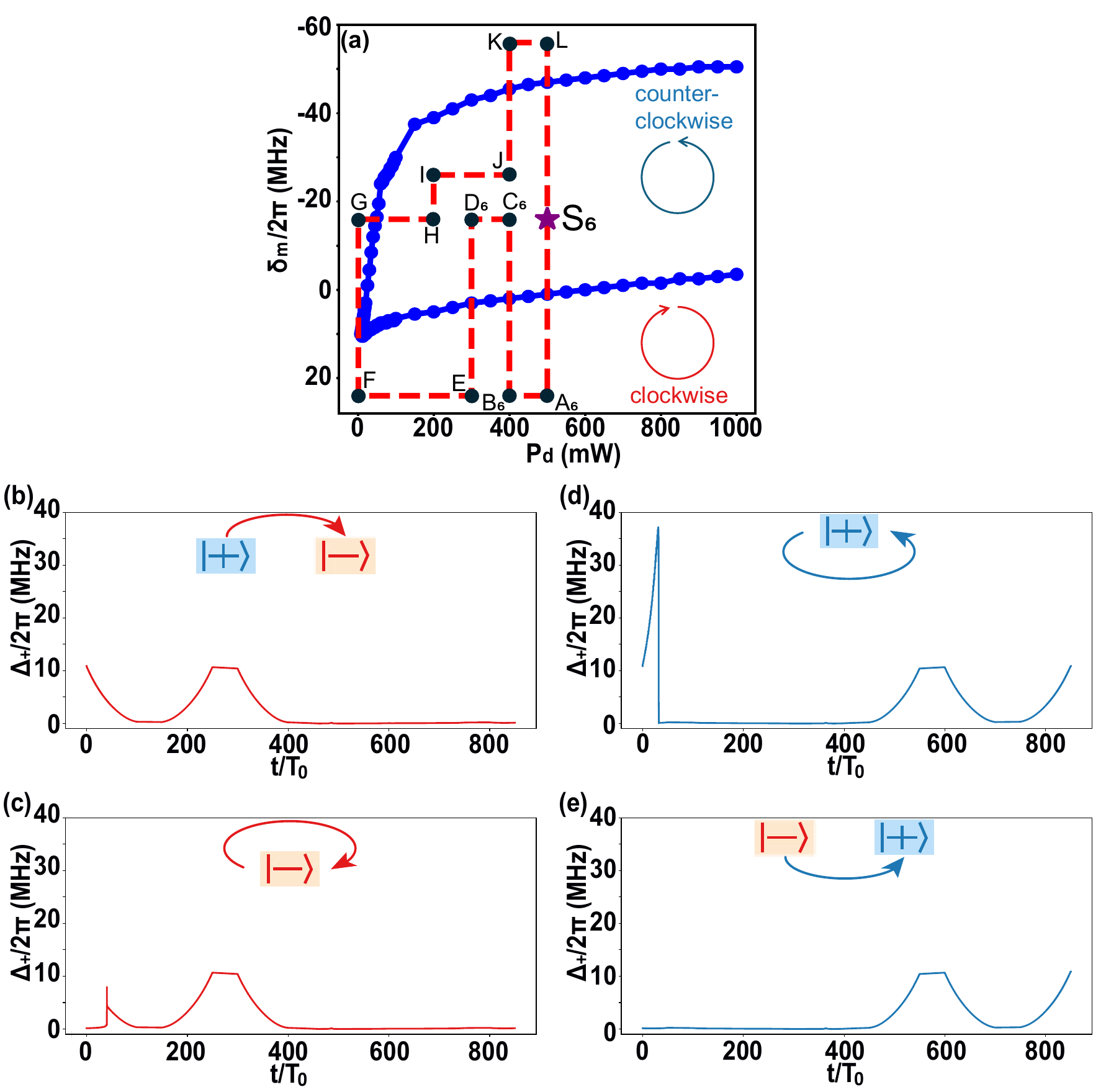}
	\caption{The Trajectory of loop $\rm L_6$ and dynamic processes along it with $\rm T_0=1\mu s$. 
    (a)he Trajectory of loop $\rm L_6$ in the $\delta_m-P_d$ parameter space. 
    The bistability boundaries are denoted by the blue line with circular markers, while the red dashed line traces loop $\rm L_6$. 
    Red and blue arrows indicate the CW and CCW evolution directions, respectively. 
    Point S marks the starting position, and points A through L define the vertices of the loop $\rm L_6$. 
    (b) Dynamically encircling the singularity nexus starting from the state $|+\rangle$ on the higher-frequency surface in clockwise direction. 
    (c) Dynamically encircling the singularity nexus starting from the  state $|-\rangle$ on the lower-frequency surface in clockwise direction. 
    (d) Dynamically encircling the singularity nexus starting from the state $|+\rangle$ on the higher-frequency surface in counterclockwise direction. 
    (f) Dynamically encircling the singularity nexus starting from the state $|-\rangle$ on the lower-frequency surface in counterclockwise direction. 
    The upward and downward protrusions arise from oscillations induced by parameter variations during the evolution process.}
	\label{Loop6}
\end{figure}

\begin{figure}[!h]
	\centering
	\includegraphics[width=0.75\textwidth]{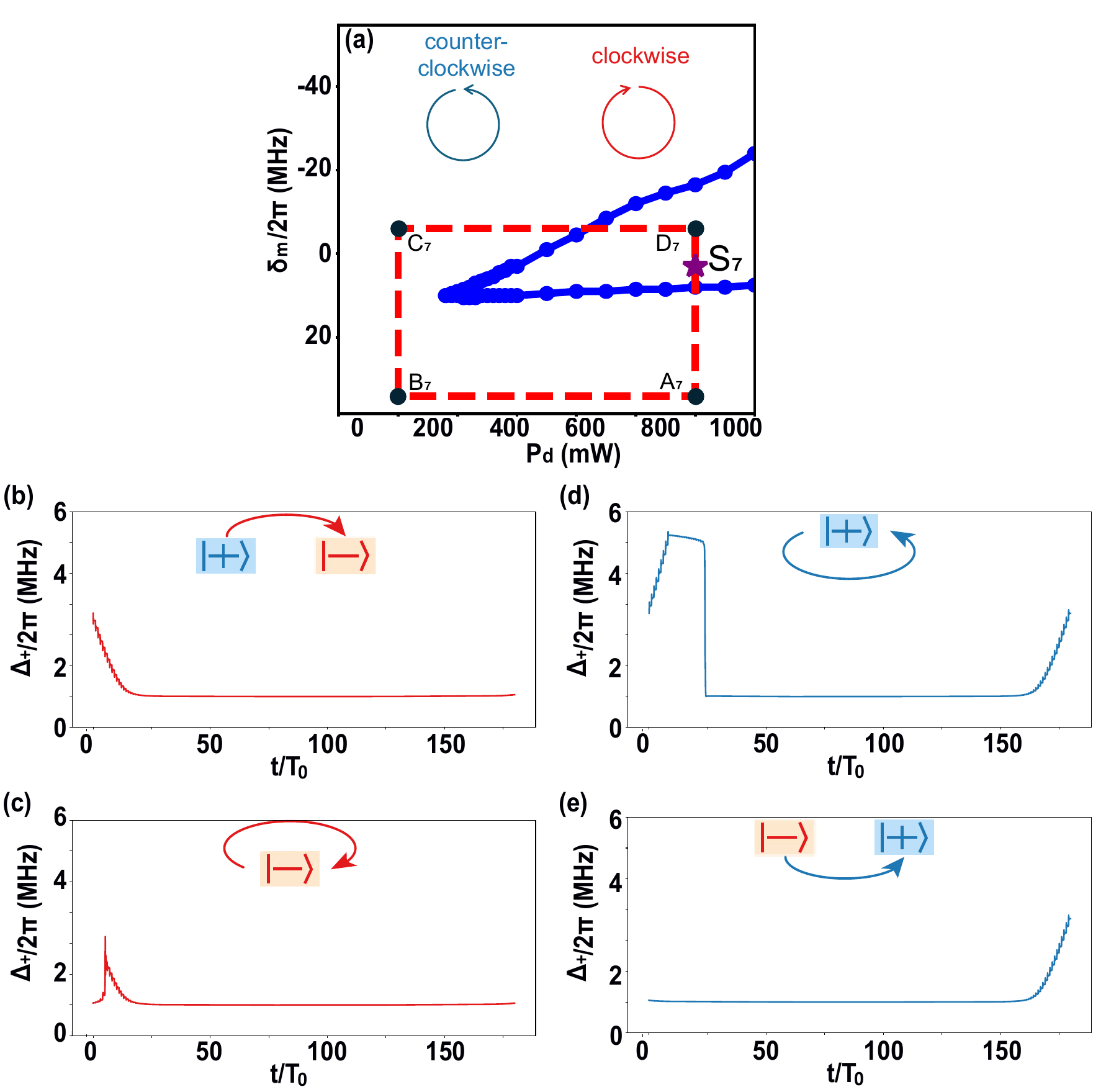}
	\caption{The Trajectory of loop $\rm L_7$ and dynamic processes along it with $\rm T_0=1\mu s$. 
    (a)he Trajectory of loop $\rm L_7$ in the $\delta_m-P_d$ parameter space. The bistability boundaries are denoted by the blue line with circular markers, while the red dashed line traces loop $\rm L_7$. Red and blue arrows indicate the CW and CCW evolution directions, respectively. Point S marks the starting position, and points A through L define the vertices of the loop $\rm L_7$. (b) Dynamically encircling the singularity nexus starting from the state $|+\rangle$ on the higher-frequency surface in clockwise direction. (c) Dynamically encircling the singularity nexus starting from the  state $|-\rangle$ on the lower-frequency surface in clockwise direction. (d) Dynamically encircling the singularity nexus starting from the state $|+\rangle$ on the higher-frequency surface in counterclockwise direction. (f) Dynamically encircling the singularity nexus starting from the state $|-\rangle$ on the lower-frequency surface in counterclockwise direction. The upward and downward protrusions arise from oscillations induced by parameter variations during the evolution process.}
	\label{Loop7}
\end{figure}

\begin{figure}[!h]
	\centering
	\includegraphics[width=0.75\textwidth]{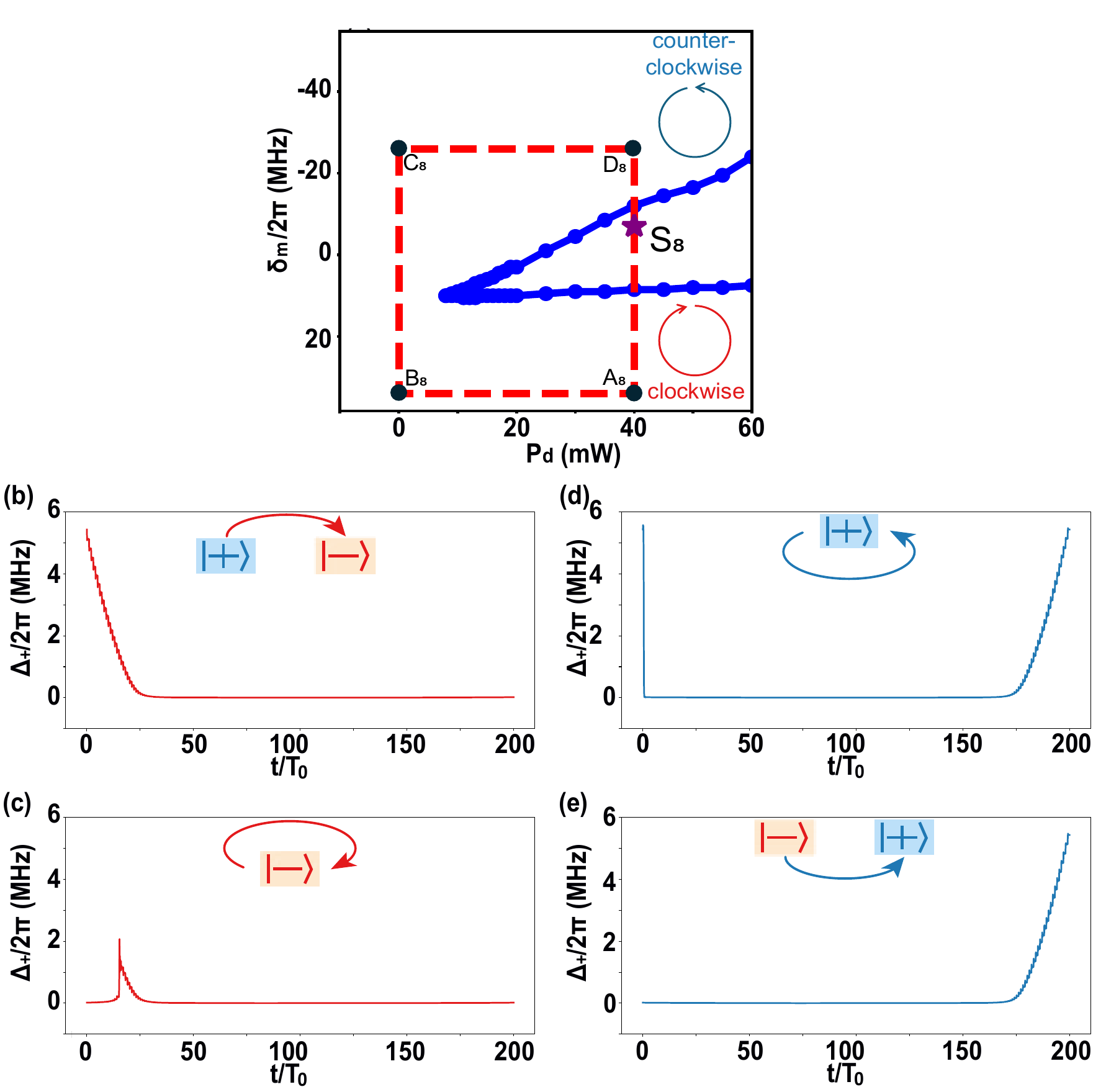}
	\caption{The Trajectory of loop $\rm L_8$ and dynamic processes along it with $\rm T_0=1\mu s$. 
    (a)he Trajectory of loop $\rm L_8$ in the $\delta_m-P_d$ parameter space. The bistability boundaries are denoted by the blue line with circular markers, while the red dashed line traces loop $\rm L_8$. Red and blue arrows indicate the CW and CCW evolution directions, respectively. Point S marks the starting position, and points A through L define the vertices of the loop $\rm L_8$. (b) Dynamically encircling the singularity nexus starting from the state $|+\rangle$ on the higher-frequency surface in clockwise direction. (c) Dynamically encircling the singularity nexus starting from the  state $|-\rangle$ on the lower-frequency surface in clockwise direction. (d) Dynamically encircling the singularity nexus starting from the state $|+\rangle$ on the higher-frequency surface in counterclockwise direction. (f) Dynamically encircling the singularity nexus starting from the state $|-\rangle$ on the lower-frequency surface in counterclockwise direction. The upward and downward protrusions arise from oscillations induced by parameter variations during the evolution process.}
	\label{Loop8}
\end{figure}

To further demonstrate the determinism of the nexus-encirclement-induced chirality, we first simulate the dynamical evolution along three distinct trajectories: $\rm L_6$ (an irregular path), $\rm L_7$ (loop $\rm L$ compressed along the $\delta_m$ axis) and $\rm L_8$ (loop $\rm L$ compressed along the $P_d$ axis). 
The geometric configurations of these loops are depicted in Figs.~\ref{Loop6}(a), \ref{Loop7}(a), and \ref{Loop8}(a), respectively, with their corresponding parameter coordinates detailed in Table~\ref{Parameters of Loops678}. 
As illustrated in Figs.~\ref{Loop6}-\ref{Loop8}, clockwise (CW) evolution deterministically drives both initial states toward state $\left\vert -\right\rangle$ on the lower-frequency surface, whereas counter-clockwise (CCW) evolution steers them toward state $\left\vert +\right\rangle $ on the higher-frequency surface. 
These numerical results confirm a robust chiral state transfer mechanism wherein the final state depends solely on the encirclement direction, completely independent of the initial conditions. 
Consequently, this verifies the inherent robustness of the chirality under trajectory deformation.

Furthermore, our experiment is conducted at room temperature, inherently exposing the system to ambient thermal and environmental noise. Additionally, imperfections in the microwave components and transmission lines inevitably introduce fluctuations in the drive power and frequency. Despite these non-ideal conditions, deterministic chiral state transfer is successfully achieved along loops encircling the nexus. These results support the operation of our scheme under the ambient conditions used in the experiment and show that the observed chiral response persists for the selected loop deformations.

\normalem
\bibliography{SM}